\RequirePackage{xcolor}
\documentclass[journal,twoside,web]{ieeecolor}
\usepackage{generic}
\usepackage{subcaption}

\usepackage{graphics} 
\usepackage{amsmath} 
\usepackage{amssymb,mathtools}  
\usepackage{xcolor}
\definecolor{violet}{rgb}{0,0,0}
\usepackage{pgfplots,subcaption}
\usepackage[hidelinks]{hyperref}
\usepackage{verbatim}
\usepackage{booktabs}

\pgfplotsset{width=4.5cm,compat=1.9}
\usepgfplotslibrary{fillbetween}

\newsavebox{\measurebox}

\usepackage{amsthm}

\newtheorem{proposition}{Proposition}
\newtheorem{lemma}{Lemma}
\newtheorem{theorem}{Theorem}

\theoremstyle{definition}
\newtheorem{assumption}{Assumption}
\newtheorem{problem}{Problem}
\newtheorem{example}{Example}

\newtheorem{remark}{Remark}

\usepackage{tikz}
\usetikzlibrary{shapes,arrows,positioning,calc,arrows.meta}

\tikzset{
block/.style = {draw, fill=white, rectangle, minimum height=1.5em, minimum width=1.5em},
tmp/.style  = {coordinate}, 
sum/.style= {draw, fill=white, circle, node distance=1cm},
input/.style = {coordinate},
output/.style= {coordinate},
pinstyle/.style = {pin edge={to-,thin,black}
}
}
\tikzstyle{arrow} = [thick,->,>=stealth]

\usepackage{pgfplots}
\pgfplotsset{
  compat  = 1.13,
  samples = 100,
}

\usepackage[breakable, theorems, skins]{tcolorbox}

\definecolor{bg}{rgb}{0.95,0.95,0.95}
\DeclareRobustCommand{\mybox}[2][bg]{%
\begin{tcolorbox}[   
        breakable,
        left=0pt,
        right=0pt,
        top=0pt,
        bottom=0pt,
        colback=#1,
        colframe=#1,
        width=\dimexpr\columnwidth\relax, 
        enlarge left by=0mm,
        boxsep=5pt,
        arc=0pt,outer arc=0pt,
        ]
        #2
\end{tcolorbox}
}

\providecommand{\setArg}[2]{\left\{ {#1} \,\,\middle|\,\, {#2} \right\}}
\providecommand{\edit}[1]{{\color{red} #1}}

\providecommand{\revise}[1]{#1}

\title{\LARGE \bf
Guaranteeing System-Level Properties \\
in Genetic Circuits with Feedback
}

\author{Yigit~Narter$^{*}$, Nicholas~Nolan$^{*}$, Emma~L.~Peterman,
Kate~E.~Galloway, Ayush~Pandey, Eduardo~D.~Sontag,
Inigo~Incer$^{\dagger}$, and Domitilla~Del~Vecchio$^{\dagger}$
\thanks{This work was supported by
AFOSR MURI Grant \#FA9550-22-1-0316 and by the ASEE and NSF through the
eFellows Program.}%
\thanks{$^{*}$Y. Narter and N. Nolan contributed equally to this work.
$^{\dagger}$Corresponding authors.}%
\thanks{Y. Narter and I. Incer are with the Department of Electrical
Engineering and Computer Science, University of Michigan,
Ann Arbor, MI 48109 USA
(e-mail: narter@umich.edu; iir@umich.edu).}%
\thanks{N. Nolan is with the Department of Biological Engineering,
Massachusetts Institute of Technology, Cambridge, MA 02139 USA
(e-mail: ncn@mit.edu).}%
\thanks{E. L. Peterman and K. E. Galloway are with the Department
of Chemical Engineering, Massachusetts Institute of Technology,
Cambridge, MA 02139 USA
(e-mail: emmap@mit.edu; katiegal@mit.edu).}%
\thanks{A. Pandey is with the Department of Electrical Engineering,
University of California, Merced, CA 95343 USA
(e-mail: ayushpandey@ucmerced.edu).}%
\thanks{E. D. Sontag is with the Departments of Electrical and
Computer Engineering and Bioengineering, Northeastern University,
Boston, MA 02115 USA
(e-mail: e.sontag@northeastern.edu).}%
\thanks{D. Del Vecchio is with the Departments of Mechanical
Engineering and Biological Engineering, Massachusetts Institute
of Technology, Cambridge, MA 02139 USA
(e-mail: ddv@mit.edu).}%
}

\begin{document}

\maketitle
\thispagestyle{empty}
\pagestyle{empty}

\begin{abstract}
Synthetic genetic circuits are engineered by connecting modules together by their inputs and outputs. Shared cellular resources required for gene expression, however, create unwanted coupling between modules, leading to {\it implicit feedback}. Hence, even circuits without feedback in their intended design still have feedback in them. With feedback, explicit or implicit, the steady-state input/output relation of a system is implicitly given. Therefore, determining least restrictive parameter constraints to meet desired input/output specifications requires brute-force numerical solution of nonlinear equations and exhaustive exploration of high-dimensional parameter spaces. In this paper, we propose a formal approach that avoids exhaustive exploration. We formulate the problem as elimination of universal quantifiers over the input and output variables and, instead of solving the implicit equation, we use an invariance condition. This replacement is exact when the input/output map is available in closed form and provides sufficient conditions for implicitly defined maps when the map is continuous, the solution is unique, and the set of outputs is convex and compact. Furthermore, quantifiers are then eliminated by only taking extrema, provided monotonicity conditions are satisfied by the specifications and by the system. Without monotonicity, we can still use this approach to quantifier elimination, although incurring in some conservatism, by keeping internal signals as quantified variables and by placing bounds on them to make specifications monotone. We illustrate our approach on three examples, two with implicit feedback and one with explicit feedback: multiplexed biosensors, signaling cascades, and a bistable genetic switch.
\end{abstract}



\section{Introduction}
\label{knxqhbgdk}
\PARstart{S}{ynthetic} biology is an engineering field that uses core biomolecular processes to develop biological circuits that achieve a desired end goal. \revise{The field has a wide variety of applications, including medical diagnostics  \cite{pardee2016rapid,pardee2014based} --- in which  engineered bacteria are   deployed into the mammalian gut microbiome and used as more sensitive early-warning systems for high-risk patient conditions, or as sense-and-respond systems that deliver drug continuously based on biomarkers of health status \cite{riglar2017engineered, zou2023biomarker}.
Synthetic biology has further applications in   regenerative medicine and therapeutics \cite{ilia2023synthetic, tewary2018stem, chowdhury2019programmable}, and in fields such as remote environmental sensing and bioremediation, where  engineered bacteria detect low concentrations of relevant or toxic chemicals \cite{wan2019cascaded, thai2023synthetic}. 
%
The field  also offers possible solutions to long-term space travel missions, in problems such as  waste upcycling and in-flight fuel generation \cite{averesch2023microbial,berliner2024domains,menezes2015towards}.}

\revise{The field was based on circuit design concepts from electrical engineering, where a library of modules with   defined input-output relationships are assembled to create sophisticated systems \cite{endy2005foundations, canton2008refinement}. 
%
 However, biological modules' input/output properties depend on the context of the system they are inserted into, a phenomenon called context-dependence   \cite{cardinale2012contextualizing,ceroni2015quantifying, grunberg202041}.   These context effects introduce an implicit feedback between modules; even if one module is not directly interacting with another, its presence is perturbing the cellular environment, which, in turn,  impacts  the behavior of the other \cite{qian9425005}. A well-characterized instance of this implicit feedback is   resource sharing. It has been shown that  competition for a limited pool of   resources required for gene expression     couples otherwise-independent circuits, and can entirely disrupt an intended circuit's performance \cite{gyorgy2015isocost,qian2017resource,frei2020characterization, jones2020endoribonuclease}. A recent review argues that context-dependence should be treated as an explicit design parameter rather than as an obstacle to be minimized, and surveys machine learning methods to that end \cite{osunademiguel2026beyond}.} \textcolor{violet}{Consequently, engineering genetic circuits that behave as desired remains difficult, and often relies on an iterative, expert-driven process.}

\revise{In this paper, we consider an approach for context-aware design of synthetic genetic circuits  that focuses on the formalization of a system with implicit or explicit feedback under the theory of \textit{assume-guarantee contracts} \cite{benveniste2018contracts, incer2025pacti}. Contracts are a type of formal specification which consists of two parts: the assumptions on a system's input and the guarantees on module behavior that should hold when the assumptions are satisfied \cite[Sec.~5]{benveniste2018contracts}.} \textcolor{violet}{In our setting, the input condition $\sigma$ plays the role of the assumption, and the output specification $\phi$ that of the guarantee. In this framework, we aim to co-design several genetic modules (subsystems) by computing the most relaxed constraint on the tunable parameters of each module under which this guarantee holds given the assumption, in order to satisfy pre-fixed system-level specifications.} 

\textcolor{violet}{Computing this constraint is equivalent to the problem of quantifier elimination (QE) \cite{contextaided} which consists of removing the universally quantified system signals from the specification. This elimination is possible due to two structural properties: the steady state input/output map has a unique fixed point and the system-level specification is monotone in the system's signals. When the first property holds,  under additional technical assumptions,    the implicit steady-state relation can be replaced by an invariance condition that does not involve any implicit equations. The constraints that are generated are exact (sufficient and necessary) if the input/output map is explicit, and sufficient if it is implicit. When the second property holds, the universal quantifiers can be eliminated in closed form by substituting the extreme values of the signal ranges into the specification, thus obtaining the most relaxed parameter constraint by substitution, rather than by search over the parameter space. }

\textcolor{violet}{\textbf{Contributions.} We  (i) formulate the synthesis of parameter constraints for interconnected genetic circuits as a QE problem over steady-state input-to-output specifications when the input-output relation is only implicitly defined, as is the case with feedback, whether explicit or implicit, and demonstrate that the derived parameter constraints are exact when the input-output map is available in closed form.  We then (ii)  solve  the QE problem in closed form when the specification is monotone in the system signals.}  
\revise{This paper is an extension of the conference publication
\cite{incer2024guaranteeing}; item~(i) is the principal addition.}

\textcolor{violet}{\textbf{Related work.} The principal foundation we use to analyze interconnected biological modules is the theory of monotone systems. Angeli and Sontag~\cite{angeli2003monotone} developed a framework for monotone systems with inputs and outputs and investigated their cascade and feedback interconnections. In~\cite{angeli2004multi} they rely on the steady-state input/output characteristics to characterize multistability and hysteresis in monotone systems with positive feedback. Higher-dimensional biological signaling networks are analyzed using related graphical methods in~\cite{angeli2004detection}. While this former work describes the nature and stability of equilibria, here we instead seek to calculate constraints on design parameters that ensure specific numbers and locations of equilibria for specified input conditions. 
In related work, Ghaemi and Del Vecchio~\cite{ghaemi2014control} show that for systems that preserve an order between their inputs and outputs, a class that contains the monotone systems, the backward reachable set of a set of states to be avoided is obtained by evaluating extremal trajectories alone, and that this computation scales quadratically with the number of states. Coogan and Arcak~\cite{cooganArcak2015} later show that reachable sets of mixed monotone systems can be bounded using two evaluations of a decomposition function, which enables efficient finite-state abstraction.
We, on the other hand, use monotonicity of the specification requirements to remove universal quantifiers and calculate constraints on design parameters. It should be noted that the check of~\cite{ghaemi2014control} replaces a search over all control signals by the evaluation of the two extremal signals, which is the mechanism that Theorem~\ref{lkhbkgk} applies to the quantified system signals here.
}

\textcolor{violet}{
 Within the context of quantifier elimination, for semialgebraic formulas, there are general purpose methods  such as cylindrical algebraic decomposition~\cite{collins1975} that have a worst-case doubly exponential computational complexity~\cite{davenportHeintz1988}. When the variables are linear or quadratic, there are special methods that can be used to eliminate quantified variables, as developed by \cite{weispfenning1988complexity} and \cite{weispfenning1997quadratic}. These methods' applicability depends on restrictions on the degrees of the quantified variables. On the other hand, in our framework, the substitution points are based on the monotonicity of the specifications and not on the algebraic structure of the specification expressions. Thus, the specification functions do not have to be polynomial, as long as the corresponding extrema can be calculated. Quantifier elimination has also been applied to nonlinear control design~\cite{jirstrand1997nonlinear} and fixed-structure robust controller synthesis~\cite{anai2000fixed}. Our technique utilizes context-aided variable elimination (CAVE)~\cite{contextaided} to exploit the monotonicity of the specifications to eliminate universal quantifiers by substituting extreme points (see Theorem~\ref{lkhbkgk} and Remark~\ref{kdgckjqghd}). This gives the most general parameter restrictions for the corresponding monotone quantifier elimination problem, without resorting to general-purpose elimination. In Section~\ref{kqdxhjqbgfkjq} we have set the assumptions for implicit input/output relations, and we give sufficient conditions for such relations with an invariance formulation.
}


\textcolor{violet}{\textbf{Paper outline.} In Section~\ref{kqdxhjqbgfkjq} the problem of finding the least restrictive constraints for a system so that it satisfies a desired input-to-output specification is introduced, even when the inputs and outputs are related by implicit maps, and conditions under which this problem has a tractable sufficient solution, free of implicit equations, are identified. The problem is solved in closed form in Section~\ref{jhbgdaxjgh} for monotone specifications and under requirements on internal  decomposition into monotone subsystems. Section~\ref{onfnlqn} uses the method to design multiplexed biosensing and sequential signal processing under resource competition, and to a bistable genetic circuit, for which it provides parameter constraints that ensure two stable steady states in specified regions. The paper is concluded in Section~\ref{kljkjbgkj} and the derivation of the bistable circuit constraints is given in Appendix~\ref{app:bistable-certificate-derivation}.}

\section{Optimal constraints on system parameters}
\label{kqdxhjqbgfkjq}
\newcommand{\U}[0]{\mathcal{U}}
\newcommand{\Y}[0]{\mathcal{Y}}
\newcommand{\R}[0]{\mathbb{R}}

\textcolor{violet}{We want to find the most relaxed constraints on  system's parameters that will result in a system that satisfies input/output specifications. In this case, how should we define \emph{most relaxed}?} We provide two examples: in the first example,  the input/output map is explicit while in the second one it is implicit.

\begin{figure}[h!]
\centering
\includegraphics[width=0.48\textwidth]{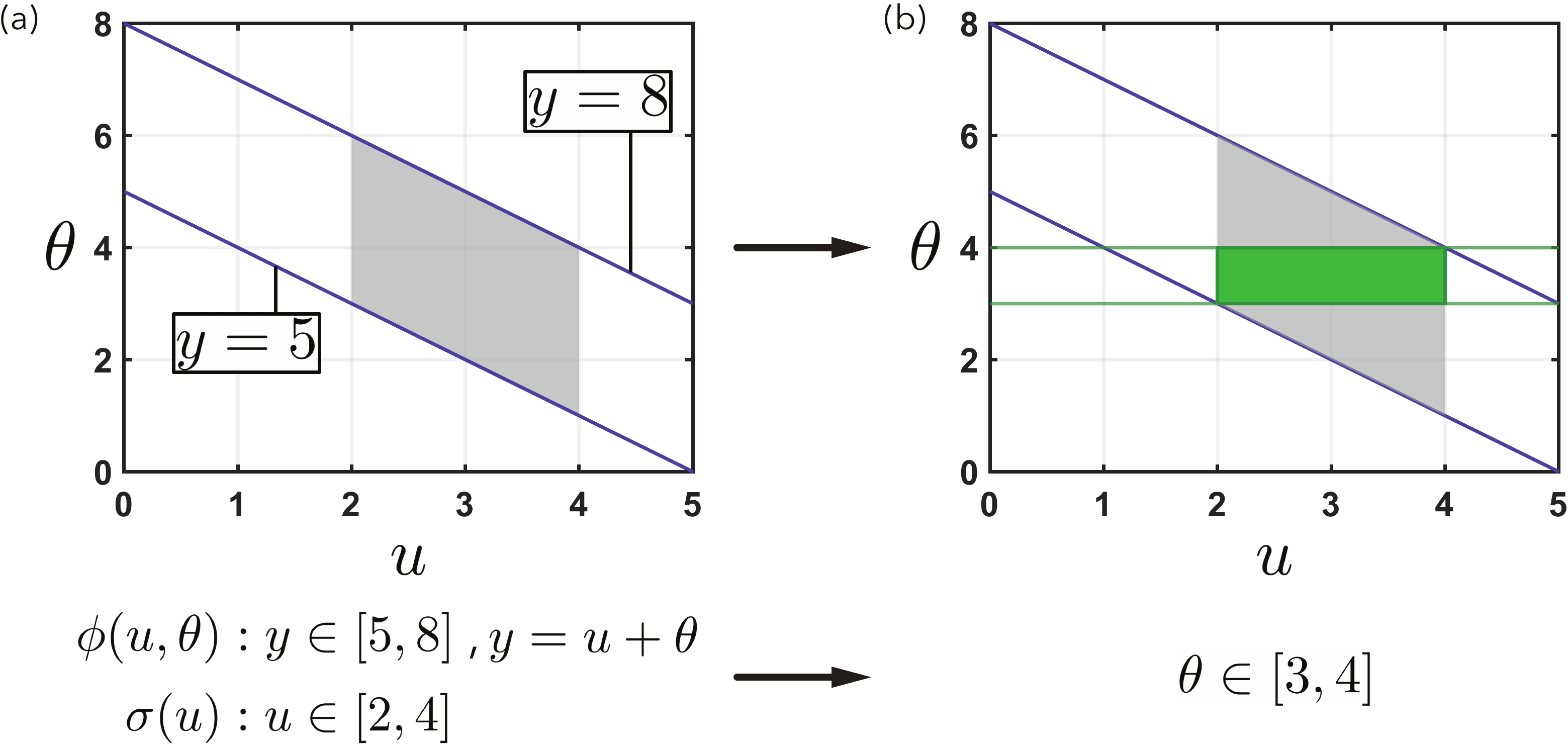}
\caption{\small \revise{To make a system satisfy (a) a specification $\phi$ (gray), we seek (b) restrictions on the parameter space that make the system satisfy our objectives (green) for all inputs in a range.}} \label{pacti-explain}
\end{figure}

\begin{example}\label{kjhcbjkdhg}
\textcolor{violet}{Let us examine a system with a single input $u$ and a single output $y$. For this system, we want to meet the following specification: the output should fulfill $5 \le y \le 8$ if the input satisfies $2 \le u \le 4$. We assume that the input/output map is explicitly given as $y = u + \theta$, where $\theta$ is a design parameter. Figure~\ref{pacti-explain}(a) displays this system specification. We want to determine the most relaxed condition on $\theta$ so that, for all values of $u$ satisfying $2 \le u \le 4$, the system will achieve its goal if a given $\theta^*$ fulfills this condition. The most relaxed condition we can put on $\theta$ is $3 \le \theta \le 4$, as Figure~\ref{pacti-explain}(b) illustrates. In fact, there are values of $u$ in the set $[2,4]$  that cause the system to fall short of the top-level goal for values of $\theta$ outside of this range.}
\end{example}

\begin{figure}[h!]
\centering
\includegraphics[width=0.48\textwidth]{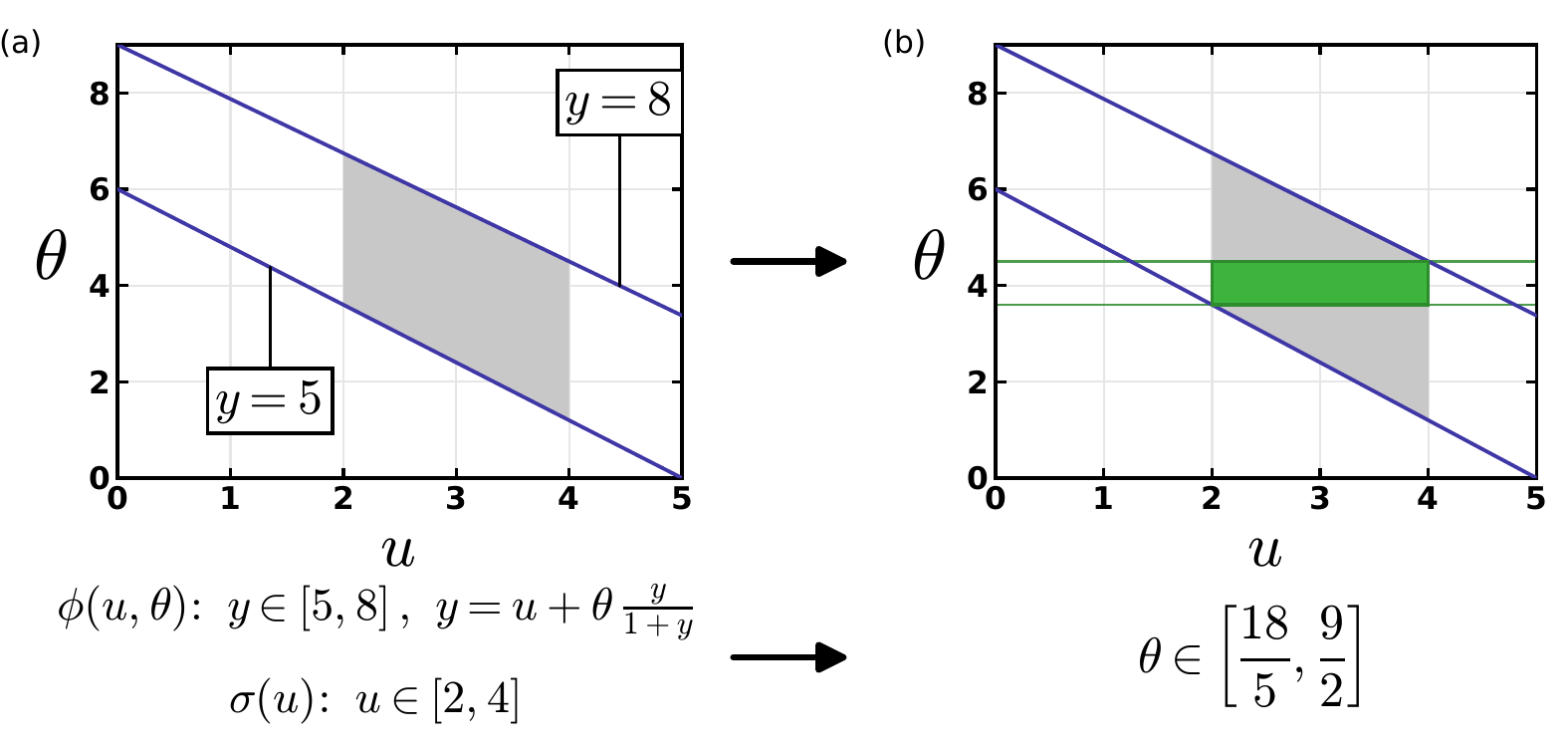}
\caption{\small \revise{The system of Example~\ref{qpwmzrhvdk}, in which the output is fed back. (a) The level sets $y=5$ and $y=8$ of the implicit relation are still straight lines, but they are no longer parallel. They bound the specification $\phi$ (gray). (b) The most relaxed restriction on the parameter space (green) is $18/5 \le \theta \le 9/2$.}} \label{fbxkqvjzml}
\end{figure}

\begin{example}\label{qpwmzrhvdk}
\textcolor{violet}{We now keep the specification of Example~\ref{kjhcbjkdhg} and change the input/output map to be not explicitly given. Specifically, the output should still fulfill $5 \le y \le 8$ whenever the input satisfies $2 \le u \le 4$, but the output is given as $y = u + \theta y/(1+y)$. Therefore, the output as a function of the input is given implicitly since $y$ appears on both sides of this relation. For each $u$ and $\theta$ the relation has exactly one positive solution $y$, and this solution grows with both $u$ and $\theta$. The requirement is therefore hardest to meet at the extreme inputs. The output is smallest at $u = 2$, where it must not fall below $5$, and largest at $u = 4$, where it must not exceed $8$. At the smallest admissible $\theta$, the output at $u = 2$ is exactly $5$. There we know $y$ without solving the relation, and substituting $u = 2$ and $y = 5$ gives $5 = 2 + 5\theta/6$, that is, $\theta = 18/5$. In the same way, at the largest admissible $\theta$ the output at $u = 4$ is exactly $8$, and $8 = 4 + 8\theta/9$ gives $\theta = 9/2$. The most relaxed specification we can put on $\theta$ is thus $18/5 \le \theta \le 9/2$, as Figure~\ref{fbxkqvjzml}(b) illustrates. In fact, values of $\theta$ outside this range are defeated by some admissible input. For $\theta < 18/5$ the output drops below $5$ at $u = 2$, and for $\theta > 9/2$ it rises above $8$ at $u = 4$.}
\end{example}

\revise{

Generalizing these examples, suppose that our system has 
inputs $u \in \U$,
parameters $\theta \in \Theta$, and outputs $y \in \Y$.
It is known that the outputs, inputs, and parameters are related by an implicit expression $y = f(u,y;\theta)$.
Suppose that we want the system to satisfy a specification $\phi(y)$ as long as the inputs $u$ satisfy a condition $\sigma(u)$.
Then we want to find the most relaxed constraint on $\theta$, namely $\xi(\theta)$, such that
the top-level requirement $\phi$ is satisfied
for all $u \models \sigma$\footnote{This notation, standard in logic, is read $u$ \emph{satisfies} property $\sigma$. In set notation, it is equivalent to the statement $u \in \setArg{v \in \mathcal{U}}{\sigma(v)}$, where $\mathcal{U}$ is the domain of $u$. {Also, the symbol $\land$ stands for conjunction.}} if and only if
$\xi(\theta)$ holds. In other words, we seek $\xi$ satisfying
\begin{equation}
\label{kqhjgfkbwqg}
\xi \colon \forall u \in \U \; \forall y \in \Y. \;
\sigma(u) \land \left( y = f(u,y; \theta)\right) \rightarrow 
\phi(y).
\end{equation}
As shown in \cite{contextaided}, Prop. II.1, the expression $\xi$ given is the most relaxed specification that solves the formula
$\sigma \land (y = f(u,y;\theta)) \land \xi \models \phi$.
It is the \textit{most relaxed} (or \textit{optimal}) in the sense that, if another formula $\xi'(\theta)$ is a solution to this problem, then we must necessarily have $\xi' \models \xi$.
This means that the optimal specification we can impose on $\theta$ to ensure that our system satisfies its objectives is \eqref{kqhjgfkbwqg}.

The optimal solution \eqref{kqhjgfkbwqg} can be interpreted as follows:
for all $u \in \U$ satisfying the predicate $\sigma$, the fixed points of the map $f(u,\cdot; \theta)\colon \Y \to \Y$ satisfy the predicate $\phi$.
This quantifier elimination is, in general, difficult to solve due to the presence of the implicit equation $y = f(u,y;\theta)$.
Thus, we consider alternative ways of computing constraints on the $\theta$ that guarantee that $y$ satisfies $\phi$ when $u$ satisfies $\sigma$.

A predicate for $\theta$ that comes with computational advantages is
\begin{equation}
\label{eq:opt-approx}
\psi(\theta) \colon \forall u \in \U \; \forall y \in \Y. \; \sigma(u) \land \phi(y) \rightarrow \phi(f(u,y; \theta)).
\end{equation}
It states that for all $u \in \U$ satisfying $\sigma$,
the predicate $\phi$
is invariant under the action of $f(u,\cdot; \theta)$.
This formula is more readily computable than \eqref{kqhjgfkbwqg} because there are no implicit expressions to be solved. We want to understand the conditions under which the constraints on $\theta$ computed by
\eqref{eq:opt-approx} are a refinement of those computed by
\eqref{kqhjgfkbwqg}. More formally, we have the following problem.

\mybox{
Identify restrictions on $\U, \Y, \Theta, f$ and predicates $\sigma$ and $\phi$ such that
\begin{equation}
\label{eq:problem}
\top \vdash
\psi \rightarrow \xi,
\end{equation}
\textcolor{violet}{where $\top$ denotes the formula that is always true, and $\alpha \vdash \beta$ denotes that $\beta$ follows from $\alpha$. Thus, \eqref{eq:problem} states that $\psi(\theta) \rightarrow \xi(\theta)$ holds for every $\theta \in \Theta$, i.e., that it is a tautology.}
}
We now consider two cases for which we can prove \eqref{eq:problem}.
The first is when we have an explicit input-output map, \textcolor{violet}{and the second when the map $f(u,\cdot\,;\theta)\colon \Y \to \Y$ has at most one fixed point for every $u$ satisfying $\sigma$ and every $\theta \in \Theta$.}


\subsection{Explicit input-output map}

Suppose that $y$ is related to $u$ via a map $y = f(u;\theta)$.
Then we have the following result.

\begin{proposition}
\label{mjnhgbjhasdb}
Suppose that $f(u,y;\theta) = f(u,\theta)$ and that $\phi$ is satisfied by some $y \in \Y$. Then \eqref{eq:problem} holds.
\end{proposition}
\begin{proof}
Under this assumption, the only $y$ satisfying $y = f(u;\theta)$ is
$f(u;\theta)$ itself, so \eqref{kqhjgfkbwqg} becomes $
\forall u \in \U. \; \sigma(u) \rightarrow \phi(f(u; \theta)).$ Pick
$y_0 \in \Y$ with $\phi(y_0)$, and instantiate the universally
quantified $y$ in \eqref{eq:opt-approx} at $y_0$. This yields the
same formula. Thus, we have the stronger result
$
\top \vdash
\psi \leftrightarrow \xi.
$
\end{proof}

\subsection{Unique fixed points in Banach spaces}
 
In some cases, we will be able to show \eqref{eq:problem} by proving this stronger result:

\begin{lemma}
\label{klmjnhxckjdgq}
    Let
    \begin{align*}
        \Xi(u,y;\theta) \colon &\left( y = f(u,y; \theta)\right) \rightarrow \phi(y)  \text{ and} \\
        \Psi(u,y;\theta) \colon &
        \phi(y) \rightarrow \phi(f(u,y; \theta)).
    \end{align*}
    Suppose that
    \[
    \top \vdash
    \forall u \in \U.\; \sigma(u) \to \left [
    \begin{aligned} 
    & (\forall y \in \Y.\;
    \Psi(u,y;\theta)) \to \\
    & 
    (
    \forall y \in \Y.\;
    \Xi(u,y;\theta))
    \end{aligned}
    \right ]
    .
    \]
    Then \eqref{eq:problem} holds.
\end{lemma}
\begin{proof}
    We have
    \begin{align*}
    & \forall u \in \U.\; \sigma(u) \to \left [
    \begin{aligned}
    & 
    (\forall y \in \Y.\;
    \Psi(u,y;\theta)) \to 
    \\
    &
    (
    \forall y \in \Y.\;
    \Xi(u,y;\theta))
    \end{aligned}
    \right ] \\
    \Leftrightarrow &
    \forall u \in \U.\;
    \begin{aligned}
    &
    \left [ \sigma(u) \to (\forall y \in \Y.\;
    \Psi(u,y;\theta)) \right ] \to \\ & 
    \left [
    \sigma(u)
     \to 
    (\forall y \in \Y.\;
    \Xi(u,y;\theta))
    \right ]
    \end{aligned}
    \\
    \Leftrightarrow &
    \forall u \in \U.\;
    \begin{aligned}
    &
    \left[ \forall y \in \Y.\; \sigma(u) \to (
    \Psi(u,y;\theta)) \right] \to \\ &
    \left [
    \forall y \in \Y.\;
    \sigma(u)
     \to 
    (
    \Xi(u,y;\theta))
    \right ]
    \end{aligned}
    \\
    \Rightarrow &
    \begin{aligned}[t]
    &
    \left( \forall u \in \U.\; \forall y \in \Y.\; \sigma(u) \to 
    \Psi(u,y;\theta) \right) \to \\
    &
    \left (
    \forall u \in \U.\; 
    \forall y \in \Y.\;
    \sigma(u)
     \to 
    \Xi(u,y;\theta)
    \right )
    \end{aligned} \\
    \Leftrightarrow \;& 
    \psi \to \xi,
    \end{align*}
    where the implication follows from the fact that $(\forall x\, (\phi \to \xi)) \rightarrow ((\forall x\, \phi) \to (\forall x\, \xi))$---see Theorem 6.8.1, T47 of \cite{Borceux-1994}.
\end{proof}

The significance of this lemma is it enables us to show~\eqref{eq:problem} by
first fixing a $u$ satisfying $\sigma(u)$ and then showing that
$(\forall y \in \Y.\; \Psi(u,y;\theta)) \to (
    \forall y \in \Y.\;
    \Xi(u,y;\theta))$ holds, i.e.,
if $\phi$ is invariant under $f(u,\cdot; \theta)$ then 
the fixed points of $f(u,\cdot; \theta)$ satisfy $\phi$.
\textcolor{violet}{Invariance of $\phi$ under $f(u,\cdot\,;\theta)$ says that $f(u,\cdot\,;\theta)$ maps the set of outputs that satisfy $\phi$ into itself. When this set is nonempty, convex and compact, Schauder's fixed point theorem~\cite[Thm.~7.1]{shapiro2016schauder} gives a fixed point of $f(u,\cdot\,;\theta)$ inside it, and uniqueness of the fixed point then gives \eqref{eq:problem}.}



\begin{theorem}
\label{jhnqgjhc}
Let
$\Y$ be a Banach space and \revise{suppose that the set $S := \{y \in \Y \mid \phi(y)\}$ of outputs that satisfy $\phi$ is nonempty, convex and compact}.
If $f \colon \U \times \Y \times \Theta \to \Y$
is continuous in $y$ and
the map 
$y \mapsto f(u,y;\theta)$ has at most one fixed point in $\Y$ for each $u$ satisfying $\sigma$ and each $\theta \in \Theta$,
then $\eqref{eq:problem}$ holds.
\end{theorem}
\begin{proof}
Suppose
\[
\psi(\theta) \colon \forall u \in \U \; \forall y \in \Y. \; \sigma(u) \land \underbrace{(y \in S)}_{\phi(y)} \rightarrow \underbrace{f(u,y; \theta) \in S}_{\phi(f(u,y;\theta))}
\]
holds. We want to show that 
\[
\xi(\theta) \colon \forall u \in \U \; \forall y \in \Y. \; \sigma(u) \land \left( y = f(u,y; \theta)\right) \rightarrow \underbrace{(y \in S)}_{\phi(y)}
\]
holds. We make use of Lemma~\ref{klmjnhxckjdgq}. Pick $u$ that satisfies $\sigma(u)$ and suppose that
\[
\forall y \in \Y. \; \underbrace{(y \in S) \rightarrow f(u,y; \theta) \in S}_{\Psi(u,y;\theta)}.
\]
Since the nonempty, convex, compact set $S$ is invariant under $f(u, \cdot; \theta)$ and $f$ is continuous, $f(u, \cdot; \theta)$ must have a fixed point in $S$ by Schauder's fixed point theorem~\cite[Thm.~7.1]{shapiro2016schauder}. By the assumption of the theorem this map has at most one fixed point in $\Y$, so the fixed point just obtained is its only one, and every fixed point of the map satisfies $\phi$. This means that we have
\[
\forall y \in \Y. \; \underbrace{y = f(u,y; \theta) \rightarrow (y \in S)}_{\Xi(u,y;\theta)}.
\]
Using Lemma~\ref{klmjnhxckjdgq}, we conclude that \eqref{eq:problem} holds.
\end{proof}

\section{Computing the constraints on system parameters when specifications are monotone}
\label{jhbgdaxjgh}

Our objective is to
compute constraints on system parameters $\theta \in \Omega$
that will ensure that
the system's outputs $y \in \Y$ satisfy the property $\phi$
when the inputs $u \in \U$ satisfy $\sigma$.
Proposition~\ref{mjnhgbjhasdb} and Theorem~\ref{jhnqgjhc}
tell us that \eqref{eq:opt-approx} provides such constraints on the parameters
$\theta$ under certain assumptions.
Section \ref{onfnlqn} will show that these assumptions are satisfied for realistic scenarios.
In this section,
we turn our attention to the computation of~\eqref{eq:opt-approx}.

First we observe that~\eqref{eq:opt-approx} does not distinguish between inputs $u$ and outputs $y$. Thus, we can solve this quantification if we have a solution for an expression of the form
\begin{equation}
\label{jdgbkchfbg}
\forall u. \; \sigma(u) \rightarrow \phi(u; \theta),
\end{equation}
where we have gathered all quantified variables in the symbol $u$.
}%
\textcolor{violet}{ The work of \cite{contextaided} presents the answer to \eqref{jdgbkchfbg} as a generic optimization problem. Here,  we use a particular structure of the system-level requirements to derive a closed-form expression for the problem's solution.}

\medskip

\textcolor{violet}{We will examine a system with $m$ inputs $u_i$ as a general framework. We assume that the inputs $u$ satisfy $\sigma(u) \colon \bigwedge_i \sigma_i(u_i)$, where $\sigma_i \colon u_i \in U_i$ for given sets $U_i$, and we want our system to satisfy the specification \revise{$\phi(u,\theta) \colon \bigwedge_j \phi_j(u,\theta)$}.}


\begin{assumption}\label{jhgdkjqh}
We assume that we can write \revise{$\phi_j(u,\theta)$} in the form $F_j(G_1^j(u_1), \ldots, G_m^j(u_m), \theta) \ge 0$, where $\theta$ is a vector with $o$ entries and the functions $F_j(x_1, \ldots, x_m, \theta)$ are monotone in their first $m$ arguments. \revise{We also assume that each $U_i$ is compact and that each $G_i^j$ is continuous, so that the extrema in~\eqref{eq:g-opt} are attained.}
\end{assumption}
  
As before, we seek the most relaxed constraint $\psi$ on the system parameters $\theta_i$ such that $\phi$ is satisfied when $\sigma$ holds. We define 
{\small
\begin{equation}\label{eq:g-opt}
  g_i^j = \begin{cases}
    \min\limits_{u \models \sigma} G_i^j(u_i) & {\text{if }}\frac{\partial F_j}{\partial x_i}(G_1^j(u_1), \ldots, G_m^j(u_m), \theta) \ge 0 \\ & {\text{for all }} u_k \models \sigma_k \\
    \max\limits_{u \models \sigma} G_i^j(u_i) & \text{otherwise}.
  \end{cases}
\end{equation}}
Next, we state a lemma and our main result:

\begin{lemma}\label{lqnfhkw}
Under Assumption 1, 
$\forall u_1. \sigma_1(u_1) \Rightarrow (F_j(G^j_1(u_1), \ldots, G^j_m(u_m), \theta) \ge 0)$ is equivalent to
$F_j(g_1^j, G^j_2(u_2), \ldots, G^j_m(u_m), \theta) \ge 0$, where $g_1^j$ is given by \eqref{eq:g-opt}.
\end{lemma}
\begin{proof}
From Proposition II.3 of \cite{contextaided}, we know that
$(F_j(G^j_1(u_1), \ldots, G^j(u_m), \theta) \ge 0) \land \sigma_1(u_1) \models (F_j(g^j_1, G^j_2(u_2), \ldots, G^j_m(u_m), \theta) \ge 0)$ and that
$(F_j(g_1, G^j_2(u_2), \ldots, G^j_m(u_m), \theta) \ge 0) \models (F_j(G^j_1(u_1), G^j_2(u_2), \ldots, G^j_m(u_m), \theta) \ge 0)$.
Existentially quantifying the first formula over $u_1$ yields
$(F_j(G^j_1(u_1), \ldots, G^j(u_m), \theta) \ge 0) \models (F_j(g^j_1, G^j_2(u_2), \ldots, G^j(u_m), \theta) \ge 0)$. 
The lemma follows.
\end{proof}

\textcolor{violet}{The lemma eliminates $u_1$. The remaining variables are eliminated by applying it repeatedly, which gives Theorem~\ref{lkhbkgk}.}

\begin{theorem}\label{lkhbkgk}
Under Assumption~\ref{jhgdkjqh}, the most relaxed specification $\psi(\theta)$ that ensures that the system satisfies \revise{$\phi(u,\theta)$} when the inputs satisfy $\sigma(u)$ is
$$\psi(\theta) \colon \bigwedge_j F_j(g^j_1, \ldots, g^j_m, \theta) \ge 0,$$%
where the $g^j_i$ are given by \eqref{eq:g-opt}.
\end{theorem}
\begin{proof}
We compute $\psi$ from \eqref{jdgbkchfbg}:
\begin{align*}
\psi \colon& \forall u. (\bigwedge_i \sigma_i(u_i) \Rightarrow \bigwedge_j \phi_j) \\
\colon & \bigwedge_j \forall u_1 \ldots u_m. (\bigwedge_i \sigma_i(u_i) \Rightarrow \phi_j)
\intertext{Applying Proposition II.2 of \cite{contextaided}, yields}
\psi \colon & \bigwedge_j \forall u_2 \ldots u_m. \bigwedge_{i > 1} \sigma_i(u_i) \Rightarrow (\forall u_1. \sigma_1(u_1) \Rightarrow \phi_j) \\
\intertext{By Lemma \ref{lqnfhkw}, we get}
\psi \colon & \bigwedge_j \forall u_2 \ldots u_m. \bigwedge_{i > 1} \sigma_i(u_i) \Rightarrow \left( \begin{aligned} & F_j(g_1^j, G^j_2(u_2), \ldots, \\ & G^j_m(u_m),\theta) \ge 0 \end{aligned} \right)
\end{align*}
Repeatedly applying Proposition II.2 of \cite{contextaided} and Lemma \ref{lqnfhkw} to the rest of the $u$ variables yields the theorem.
\end{proof}

\begin{remark}\label{kdgckjqghd}
Oftentimes, our constraint $\sigma$ will be of the form
$\bigwedge_i u_i^L \le u_i \le u_i^H$. If all $G_i^j$ are monotonically increasing, we can directly compute \eqref{eq:g-opt}:
\begin{equation*}
g_i^j = \begin{cases}
  G_i^j(u_i^L) & \frac{\partial F_j}{\partial x_i}(G_1^j(u_1), \ldots, G_m^j(u_m), \theta) \ge 0,\\ & u_k \models \sigma_k \\
  G_i^j(u_i^H) & \text{otherwise}.
\end{cases}
\end{equation*}
\end{remark}

Theorem~\ref{lkhbkgk} yields the most relaxed constraints on the parameter space that solve our problem. This theorem and Remark \ref{kdgckjqghd} allow us to solve \eqref{jdgbkchfbg} by a simple substitution of values in $\phi$ for the variable we are eliminating. For instance, in Example~\ref{kjhcbjkdhg}, we wanted the system to meet the top-level requirement $\phi(u,\theta) \colon \phi_1 \land \phi_2$
when $\sigma(u,\theta) \colon 2 \le u \le 4$, where 
$\phi_1(u,\theta) \colon (u + \theta - 5 \ge 0)$ and
$\phi_2(u,\theta) \colon (-u - \theta + 8 \ge 0)$.
Therefore, we can solve the QE problem for $\phi$ by solving QE problems for $\phi_1$ and $\phi_2$ independently as follows: since $\phi_1$ is increasing in $u$, and $\phi_2$ is decreasing,
Remark \ref{kdgckjqghd} tells us that the solution to the QE problem is obtained by replacing $u$ with its appropriate bound in each formula. We obtain the solution
$\psi \colon \phi_1(2,\theta) \land \phi_2(4,\theta)
$, which is equivalent to
$(\theta \ge 3) \land (4 \ge \theta)$, as we obtained before.

\textcolor{violet}{The same substitution recovers the answer of Example~\ref{qpwmzrhvdk}, in which the input/output relation is implicit. There we have $f(u,y;\theta) = u + \theta G(y)$ with $G(y) = y/(1+y)$, and \eqref{eq:opt-approx} requires $\phi_1 \land \phi_2$ for all $u$ and $y$ with $2 \le u \le 4$ and $5 \le y \le 8$, where
$\phi_1(u,y,\theta) \colon (u + \theta G(y) - 5 \ge 0)$ and
$\phi_2(u,y,\theta) \colon (-u - \theta G(y) + 8 \ge 0)$.
Negative values of $\theta$ violate $\phi_1$ at $u = 2$, so we may take $\theta \ge 0$. Since $G$ is increasing, both formulas satisfy Assumption~\ref{jhgdkjqh} with $G_1(u) = u$ and $G_2(y) = G(y)$. The formula $\phi_1$ is increasing in both arguments and $\phi_2$ is decreasing in both. Remark~\ref{kdgckjqghd} then tells us to replace $(u,y)$ with $(2,5)$ in $\phi_1$ and with $(4,8)$ in $\phi_2$. We obtain $\psi \colon \phi_1(2,5,\theta) \land \phi_2(4,8,\theta)$, which is equivalent to $(2 + 5\theta/6 \ge 5) \land (4 + 8\theta/9 \le 8)$, that is, $18/5 \le \theta \le 9/2$, as we obtained before. It should be noted that Theorem~\ref{jhnqgjhc} applies to this example. Extending $G$ by zero for $y < 0$ makes $f$ continuous on the Banach space $\Y = \R$ without adding fixed points, since $f(u,y;\theta) = u > 0$ for $y \le 0$. For $y > 0$ the fixed points are the positive roots of $y^2 + (1-u-\theta)y - u = 0$. The two roots of this quadratic have product $-u < 0$, so the fixed point is unique. The set $S = [5,8]$ is nonempty, convex and compact. Every $\theta$ in the range above therefore meets the requirement, and since Example~\ref{qpwmzrhvdk} shows that no other $\theta$ does, the invariance condition is not conservative here.}

\section{Applications}
\label{onfnlqn}

Now we   apply the methodology outlined in Section \ref{kqdxhjqbgfkjq} to compute constraints on the parameters that yield desired system-level performance in three applications of increasing complexity: a multiplexed biosensor, an AND gate, 
and a toggle switch. 
A multiplexed biosensor is a system with as many inputs $u_i$ as outputs $y_i$; when input $u_i$ is present, the corresponding output $y_i$ achieves a value reflecting the level of the input. This allows for the concurrent estimation of the level of multiple input molecules \cite{meyer2019escherichia, rottinghaus2022engineering, lin2017dual}. The logical AND gate is a two-input single-output system that  outputs high levels when both inputs are present  \cite{anderson2007environmental}. This is most readily accomplished via a cascade of inducible activators, in which each input turns on one layer of the cascade \cite{moon2012genetic}. 
%
Lastly, the toggle switch is a   means of achieving memory  of an input stimulus \cite{gardner2000construction,lebar,lugagne2017balancing}. It consists  of two modules; each module represses the other one, creating a bistable system under suitable conditions. 
\textcolor{violet}{Variants of this architecture include mutual inhibition and positive autoregulation \cite{lebar}, and our third application considers such a circuit.} 

In all applications, the system of interest is given by the interconnection of simpler modules, according to the system input/output description of Fig. \ref{fig:block-diagram}. This description allows for the inclusion of {\it implicit feedback}, via the red-dashed arrows,  that occurs when each system perturbs its environment \cite{qian2016mitigation}. In all cases, we will  use the red-dashed arrows to enact feedback interconnections between subsystems, whether implicit through environment perturbations, or explicit via intended regulatory links.  All results can be reproduced by executing the code that accompanies this paper\footnote{\url{https://github.com/pacti-org/BioPacti/blob/main/SummarizedCaseStudies/}}.

\textcolor{violet}{The three applications exercise different parts of our framework. The multiplexed biosensor has an explicit input/output map, for which Proposition~\ref{mjnhgbjhasdb} makes the invariance condition exact. In the signaling cascade, there is an implicit input/output map induced by the competition for ribosomes. Here we use Theorem~\ref{jhnqgjhc} that gives us a sufficient condition provided the internal signal is restricted to a convex compact set. Finally, the bistable circuit has no input, and the specification constrains the location of its equilibria. The elimination is now applied to the monotonicity condition that can be used to certify their existence and uniqueness in the specified regions. In all three, the quantifiers are eliminated by endpoint substitution (Remark~\ref{kdgckjqghd}).}

\subsection{Multiplexed biosensing in bacteria}

\begin{figure}
    \centering
    \includegraphics[width=0.6\columnwidth]{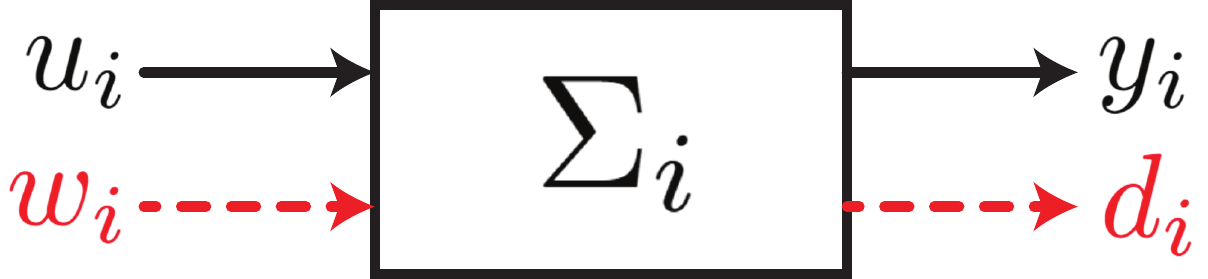}
    \caption{\small Block diagram representation of a genetic module. Subsystem $\Sigma_i$ takes as input $u_i$ and $w_i$, and outputs $y_i$ and $d_i$. Here, $u_i$ is the intended input of the module, while input $w_i$ is a disturbance input that captures the perturbation to the environment that affect system $\Sigma_i$. These include, for example, changes in the cellular resources available to this module. Similarly, $y_i$ is the intended output, while $d_i$ is a disturbance output that captures the perturbation that this system applies  to the environment  \cite{qian2016mitigation}.}
    \label{fig:block-diagram}
\end{figure}
Multiplexed biosensors are constituted of multiple input/output systems that share the same cell environment and each take a different signaling molecule as an input and releases a different  reporter protein as an output  \cite{meyer2019escherichia,rottinghaus2022engineering,lin2017dual,grazon2020progesterone}. By measuring the  reporter protein, one can thus estimate the level of the signaling molecule input.  
Typically, the input/output steady state response of each sensor is characterized in isolation, that is, when the cell has only one sensor at the time. Then, the sensors are concurrently placed in the cell. While the hope is that the input/output response will stay the same as that characterized in isolation, it actually changes when the sensors operate concurrently. This is due to resource sharing, which creates implicit feedback among the sensors \cite{gyorgy2015isocost}, as we review next.

We   consider each sensor as a subsystem $\Sigma_i$, which is a genetic module comprising the messenger RNA (mRNA) and protein dynamics, resulting from  gene expression. The effect of sharing limited gene expression resources, specifically the ribosome, has been experimentally characterized and modeled before \cite{qian2017resource,qian2016mitigation}. Specifically, referring to Fig. \ref{fig:block-diagram}, we have mRNA $m_i$ and protein $p_i$ as state variables, governed by the following dynamics:
\begin{equation} \label{single-node}
    \begin{split}
        \dot m_i &= T_i v_i(u_i) - \delta m_i \\
        \dot p_i &= R_i \frac{m_i / \kappa_i}{1 + m_i / \kappa_i + w_i} - \gamma p_i,        
    \end{split}
\end{equation}
with outputs
$$
y_i = p_i, d_i = m_i / \kappa_i,
$$
and implicit feedback interconnection rule
\begin{equation} \label{connection-rule}
    w_i = \Sigma_{j \neq i} d_j.    
\end{equation}

In this model, all parameters are positive,  output $d_i$ captures the disturbance that module $\Sigma_i$ applies to the cellular ribosome pool, while $w_i$ is the cumulative perturbation to the ribosome pool that all other modules apply, thereby affecting system $\Sigma_i$. In this system, $T_i$ is the basal transcription rate of mRNA. $R_i$ is a lumped parameter that is proportional to both the translation rate constant, as well as the total translation resources (chiefly ribosomes) in the system. 
Lastly, $\kappa_i$ is the tunable mRNA-ribosome binding dissociation constant. 

We consider $\theta_i:=1/\kappa_i$ as the tunable parameters, which  represent the ribosome binding site strengths of each mRNA. This strength is   tunable by the genetic sequence of the ribosome binding site (RBS) using tools such as the RBS calculator \cite{salis2009automated}. Beyond this, $\delta$ is the degradation rate constant of mRNA, $\gamma$ is the decay rate constant for proteins, and $v_i(u_i)$ is a Hill-like function describing the effect that the input $u_i$ has on the production of mRNA \cite{del2015biomolecular}. If $u_i$ activates gene expression, $v_i(u_i)$ is a monotonically increasing function of $u_i$; otherwise, $v_i(u_i)$ is a monotonically decreasing function. Here, we assume that $u_i$ activates transcription and so each $v_i$ is a monotonically increasing function of $u_i$. 
We are interested in studying the input/output steady-state characteristics of these systems. 

\begin{figure*}
\centering
\includegraphics[width=0.9\textwidth]{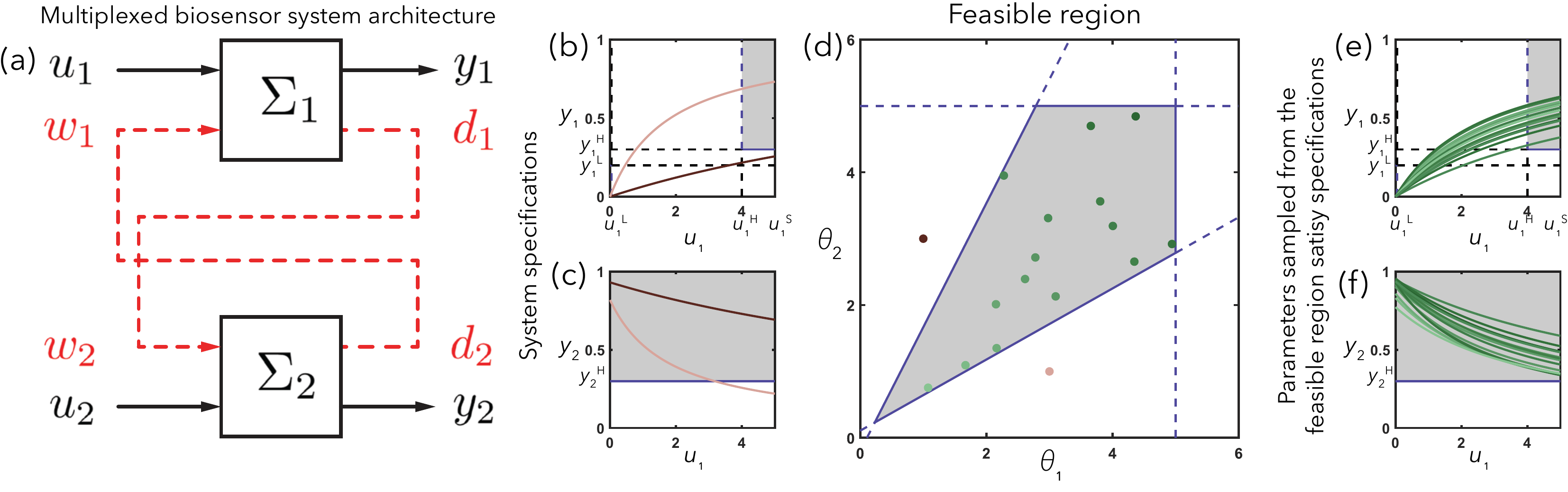}
\caption{\small \revise{Multiplexed biosensing in bacteria. (a) The system model contains two components with implicit feedback (dashed red lines) due to resource sharing. Each component $\Sigma_i$ has inputs $u_i$ and $w_i$, and outputs $y_i$ and $d_i$. 
(b) Plot of the steady-state input/output curve of $u_1$ vs. $y_1$. Vertical lines indicate the system-level specifications $u_1^L$, $u_1^H$, and $u_1^S$. Horizontal lines indicate the system-level specifications $y_1^L$ and $y_1^H$.
(c) Plot of the steady-state input/output curve of $u_1$ vs. $y_2$. The horizontal line indicates the system-level specification $y_2^H$.
(d) The feasible region generated by the specifications noted in the text. A sampling of parameters that lies within the feasible region is shown in green dots; their steady-state input-output curves are plotted in (e) and (f). The system-level requirements and constants that yield these results are shown in Table \ref{table:mx-biosensor-params}.
}} \label{fig:mx-biosensor}
\end{figure*}

For illustration, we consider two genetic modules $\Sigma_1$ and $\Sigma_2$, as shown in Figure~\ref{fig:mx-biosensor}(a).  Without resource competition, the red arrows are absent in the block diagram of Figure~\ref{fig:mx-biosensor}(a), and each output responds to its corresponding input independent of the other inputs. In this section, we  characterize the parameter space that allows, despite ribosome competition, each sensor to respond as prescribed to its own input.
 We will thus require the system to satisfy the following specification: $$y_i \ge y_i^H\;\; \text{when}\;\; u_i \in [u_i^H, u_i^S]$$ for $i \in \{1,2\}$ (Fig. \ref{fig:mx-biosensor}(b-c)). In other words, we want the outputs to exceed the thresholds $y_i^H$ when the inputs $u_i$ are appropriately bounded.  %
From (\ref{single-node}) and (\ref{connection-rule}) with $i\in \{1,2\}$, we can write the steady state value of the output as:
\begin{equation}\label{hjgxbgjf}
y_i = \frac{c_i d_i}{1 + d_1 + d_2},
\end{equation}
where $c_i = R_i / \gamma$ and $d_i = \theta_i m_i = \theta_i \frac{T_i}{\delta} v_i(u_i)$.
 Using \eqref{hjgxbgjf}, we express the top-level specification in terms of the $u_i$ and $\theta_i$:
$$
\phi(u,\theta) \colon
\bigwedge_i \frac{c_i \theta_i \frac{T_i}{\delta} v_i(u_i)}{1 + \theta_1 \frac{T_1}{\delta} v_1(u_1) + \theta_2 \frac{T_2}{\delta} v_2(u_2)} \ge y_i^H.
$$
For the inputs, we have the specification 
$$
\sigma(u) \colon \bigwedge_i u_i^H \le u_i \le u_i^S.
$$
\revise{
Since the system-level specification depends only on the input
$u$ and the parameters $\theta$,
Proposition~\ref{mjnhgbjhasdb}
 establishes that%
}
the specification of the parameters can be obtained by applying~\revise{\eqref{jdgbkchfbg}}:
\begin{equation}\label{knfgkfn}
\psi(\theta) \colon \forall u_1, u_2.\; (\sigma(u_1,u_2,\theta) \Rightarrow \phi(u_1,u_2,\theta)).
\end{equation}
We observe that we can express $\phi(u,\theta)$ in the form required by Assumption~\ref{jhgdkjqh} by setting $F_j(x_1,x_2,\theta) = \frac{c_j \theta_j x_j}{1 + \theta_1 x_1 + \theta_2 x_2} - y_j^H$ and $G_i^j(x_i) = \frac{T_i}{\delta} v_i(u_i)$. The functions $F_j$ are monotone in both arguments $x_i$ when the $\theta_i$ are nonnegative; moreover, the $G_i^j$ are monotonically increasing. This implies that we can solve the QE problem \eqref{knfgkfn} by using Remark \ref{kdgckjqghd}.

\revise{This computation yields constraints on the $\theta_i$ that ensure that the system exceeds its high thresholds $y_i^H$ when the corresponding inputs lie in a high range $[u_i^H, u_i^S]$. We can introduce an additional specification and carry out a similar, independent analysis to compute constraints on the parameters $\theta_i$ that will ensure that the outputs $y_i$ stay below low thresholds $y_i^L$ when the inputs $u_i$ lie in a similarly low range $[0, u_i^L]$.} 
Figure~\ref{fig:mx-biosensor}(d) shows the computation of constraints on the parameters $\theta_i$ to yield both high and low thresholds for the outputs $y$ for a given set of requirements and constants \revise{ given in Table \ref{table:mx-biosensor-params}}. \revise{Figures~\ref{fig:mx-biosensor}(e-f) show the input-to-output behavior of the system when implemented using parameters $\theta_i$ sampled from the feasible region shown in Figure~\ref{fig:mx-biosensor}(d).}

\begin{table}[t]
\centering
\begin{minipage}{.5\linewidth}
\centering
\captionof*{table}{Model parameter values}
\begin{tabular}{cc}
\hline
Parameter & Value \\
\hline
\(c_i\) & 1 \\[0.5ex]
\( T_i / \delta v_i(\cdot ) \) & Identity Function \\[0.5ex]
\hline
\end{tabular}
\end{minipage}%
\begin{minipage}{.5\linewidth}
\centering
\captionof*{table}{Threshold constants}
\begin{tabular}{cc}
\hline
Parameter & Value \\
\hline
        \(u_i^L\) & 0.05  \\[1ex]
        \(u_i^H\) & 4     \\[1ex]
        \(u_i^S\) & \(5\) \\[1ex]
        \(y_i^L\) & \(0.2\) \\[1ex]
        \(y_i^H\) & \(0.3\) \\[1ex]
\hline
\end{tabular}
\end{minipage}
\caption{Numerical values for parameters and constants used in generating Figure \ref{fig:mx-biosensor}.}
\label{table:mx-biosensor-params}
\end{table}

\subsection{Sequential signal processing in bacteria}

\begin{figure*}
\centering
\includegraphics[width=0.9\textwidth]{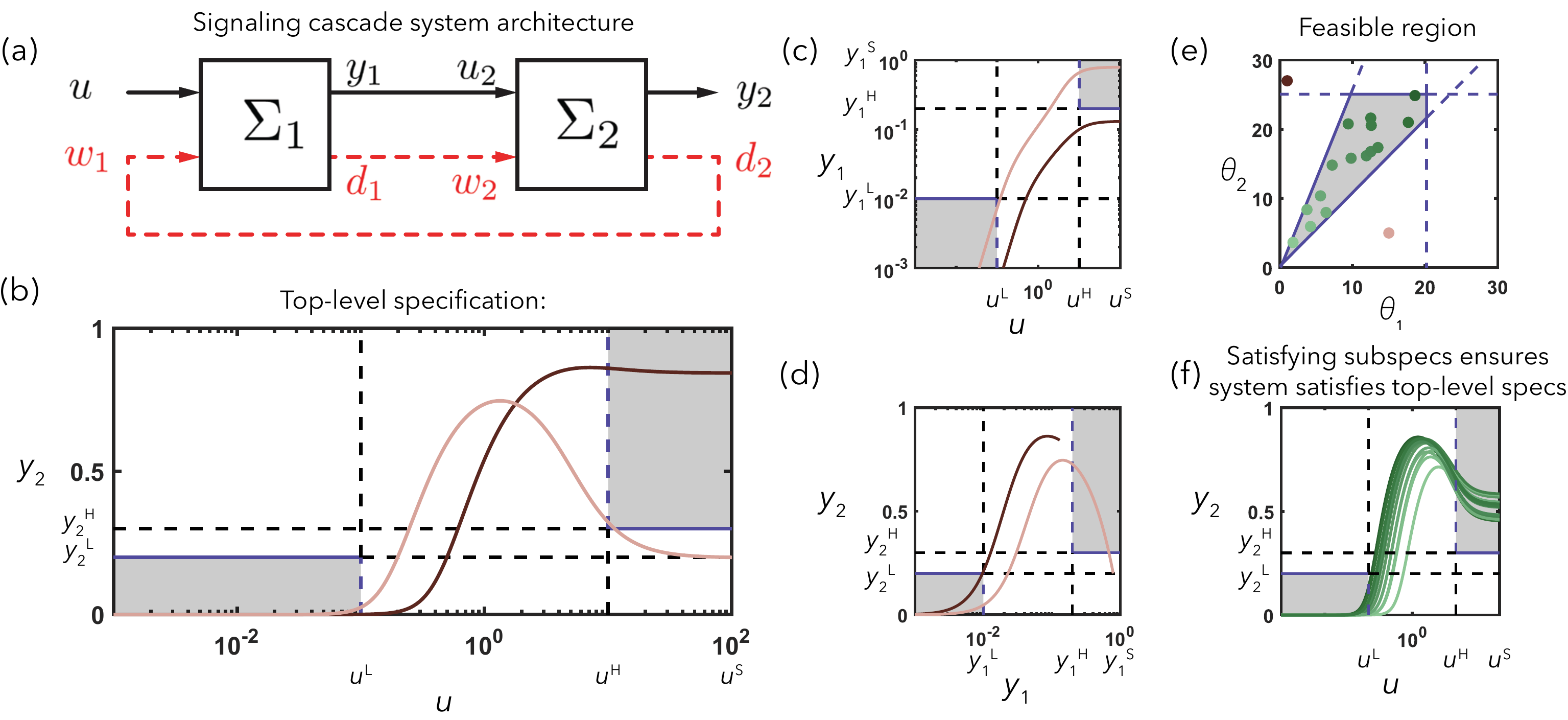}

\caption{\small \revise{Sequential signal processing circuit in bacteria. (a) The system model contains two components in series with implicit feedback (dashed red arrows) due to resource sharing. The first component $\Sigma_1$ has inputs $u$ and $w_1$, and outputs $y_1$ and $d_1$. The second component $\Sigma_2$ has inputs $u_2 = y_1$ and $w_2$, and outputs $y_2$ and $d_2$. 
(b) The steady-state input/output curve of $u$ vs. $y_2$ is shown. Vertical lines indicate the system-level specifications $u^L$, $u^H$, and $u^S$. Horizontal lines indicate the system-level specifications $y_2^L$ and $y_2^H$.
(c) The steady-state input/output curve of $u$ vs. $y_1$ is shown. Vertical lines indicate the system-level specifications $u^L$, $u^H$, and $u^S$. Horizontal lines indicate the system-level specifications $y_1^L$ and $y_1^H$.
(d) The steady-state input/output curve of $y_1$ vs. $y_2$ is shown. Vertical lines indicate the system-level specifications $y_1^L$, $y_1^H$, and $y_1^S$. Horizontal lines indicate the system-level specifications $y_2^L$ and $y_2^H$.
(e) The feasible region generated by the specifications noted in the text. A sampling of parameters that lies within the feasible region is shown in green dots, and their steady state input-output curves are plotted in (f). The system-level requirements and constants that yield these results are given in Table \ref{table:seq-circuit-params}.}} 
\label{fig:seq-circuit}
\end{figure*}

We consider a cascade of two activations, as shown in Figure~\ref{fig:seq-circuit}(a). This  cascade is a common motif in many biological circuits, as it can be used to either amplify a signal or introduce delay into a signal \cite{alon2019introduction,rosenfeld2003response}. \revise{If each of the systems in cascade is independently inducible via an external input, the final output will only be activated if all of the intermediate inputs are present, thus creating an AND gate.}

\revise{Here,  we  design the system parameters to require that as we increase the input beyond a threshold, the output remains high and does not decrease. If this were to happen, the AND gate could be nonfunctional, as a sufficiently high input could turn the system output into the low output range. } 
In fact, even if each stage has a monotonically increasing input/output response, the overall system response can be non-monotonic due to the implicit feedback arising from resource sharing \cite{qian2017resource}.

The mathematical model of this system is as in (\ref{single-node}) and (\ref{connection-rule}), with $i\in \{ 1,2\}$. For the steady state,  we find
\begin{equation}\label{kjhhjghj}
y_i = \frac{c_i d_i}{1 + d_1 + d_2},
\end{equation}
where $c_i = R_i / \gamma$ and $d_i = \theta_i m_i = \theta_i \frac{T_i}{\delta} v_i(u_i)$ for the parameters defined in (\ref{single-node}). Also, we have $u_1 \coloneqq u$ and $u_2 \coloneqq y_1$, as the systems are connected in series.   The question is to find restrictions on the space of parameters $\theta_i$ that will yield $y_2 \ge y_2^H$ in the steady state when $u$ satisfies $u^S \ge u \ge u^H$ (Fig. \ref{fig:seq-circuit}(b)).

\textcolor{violet}{
Let us now show how Theorem~\ref{jhnqgjhc} applies. By~\eqref{kjhhjghj}, $y_2$ is given explicitly in terms of $u$ and $y_1$, so the only implicit relation is the one for $y_1$. It reads $y_1=f(u,y_1;\theta)$ with $f(u,y_1;\theta)=c_1d_1/(1+d_1+d_2)$, where $d_1$ depends on $u$ and $d_2$ depends on $y_1$. We therefore take $y_1$ as the output variable of Theorem~\ref{jhnqgjhc}, in the Banach space $\R$. The map $y_1\mapsto f(u,y_1;\theta)$ has a unique fixed point for each $u$ and $\theta$. In fact, $f$ is positive for $\theta_1>0$, so every fixed point has $y_1>0$. For $y_1>0$, $f$ is nonincreasing in $y_1$ because $v_2$ is increasing, so $y_1-f(u,y_1;\theta)$ is strictly increasing. For the set $S$ we choose the interval $y_1^H\le y_1\le y_1^S$, which is nonempty, convex and compact (Fig.~\ref{fig:seq-circuit}(c-d)). Its invariance under $f(u,\cdot\,;\theta)$ is the requirement that $y_1^H\le y_1\le y_1^S$ implies $y_1^H\le f(u,y_1;\theta)\le y_1^S$ for every admissible $u$. Below, this is the bound on $y_1$ in $\sigma$ together with $\phi_1$ and $\phi_2$. When it holds, Theorem~\ref{jhnqgjhc} places the steady state of $y_1$ in $S$. The system-level property $y_2\ge y_2^H$, written as $\phi_3$ in terms of $u$ and $y_1$, then holds at the steady state as long as it holds for every $y_1$ in $S$. We can therefore compute constraints on the parameters by solving~\eqref{jdgbkchfbg}.
}

Thus, we write the system specification $\phi(u,y_1,\theta_1, \theta_2) \colon \land_{i = 1}^{3} \phi_i(u,y_1,\theta_1, \theta_2)$ given by
\vspace{-3mm}

{\small
\begin{align*}
\phi_1 \colon
& \left( \frac{y_1^H}{c_1}  \le \frac{\theta_1 \frac{T_1}{\delta} v_1(u)}{1 + \theta_1 \frac{T_1}{\delta} v_1(u) + \theta_2 \frac{T_2}{\delta} v_2(y_1)} \right)  \\
\phi_2 \colon
& \left( \frac{\theta_1 \frac{T_1}{\delta} v_1(u)}{1 + \theta_1 \frac{T_1}{\delta} v_1(u) + \theta_2 \frac{T_2}{\delta} v_2(y_1)} \le \frac{y_1^S}{c_1} \right)  \\
\phi_3 \colon
& \left( \frac{y_2^H}{c_2} \le \frac{\theta_2 \frac{T_2}{\delta} v_2(y_1)}{1 + \theta_1 \frac{T_1}{\delta} v_1(u) + \theta_2 \frac{T_2}{\delta} v_2(y_1)}   \right).
\end{align*}}%
We also have the following bounds on the variables $u$ and $y_1$:
\begin{align*}
\sigma(u, y_1) \colon & \left(u^H \le u \le u^S\right) \land \left( y_1^H \le y_1 \le y_1^S\right).
\end{align*}
Our objective is to obtain the most relaxed constraints on the parameters $\theta_i$ such that $\phi$ holds when $\sigma$ holds.
\revise{The constraints on system parameters that guarantee the satisfaction of the desired system behavior} are given by applying~\revise{\eqref{jdgbkchfbg}}:
\begin{equation}\label{nhlwlndfhl}
\psi(\theta_1, \theta_2) \colon \forall u, y_1.\; (\sigma(u, y_1) \Rightarrow \phi(u,y_1, \theta_1, \theta_2)).
\end{equation}

We observe that we can apply Theorem~\ref{lkhbkgk} and Remark~\ref{kdgckjqghd} to solve this problem for the following reason:
We can express $\phi_1$ as $\phi_1 \colon F_1(G_1^j(u),G_2^1(y_1)) \ge 0$ with $F_1(x_1, x_2, \theta_1, \theta_2) = \frac{\theta_1 x_1}{1 + \theta_1 x_1 + \theta_2 x_2} - \frac{y_1^H}{c_1}$ and $G_i^1(\cdot) = T_i/\delta v_i(\cdot)$. $F_1$ is monotone in both arguments since the $\theta_i$ are nonnegative; we also have that the $G_i^1$ are monotonically increasing. A similar reasoning applies to $\phi_2$ and $\phi_3$. This implies that Assumption~\ref{jhgdkjqh} holds, and we can solve \eqref{nhlwlndfhl} by variable substitution using Remark~\ref{kdgckjqghd}.
After solving for the constraints on the $\theta_i$ that guarantee that we will have $y_2 \ge y_2^H$ when $u^H \le u \le u^S$, we consider further constraints on the $\theta_i$ that also guarantee that the system output $y_2$ will remain below a threshold $y_2^L$ when the top level input $u$ is below a threshold $u^L$. We use a similar procedure to compute these constraints.
Figure~\ref{fig:seq-circuit}(e) shows the result of computing the parameter specifications that guarantee both thresholds simultaneously for fixed values of requirements and system constants, \revise{given in Table \ref{table:seq-circuit-params}}. \revise{Figure~\ref{fig:seq-circuit}(f) shows the input-to-output behavior of the system when implemented using parameters $\theta_i$ sampled from the feasible region shown in Figure~\ref{fig:seq-circuit}(e).} We observe that the system-level performance satisfies the objective specifications.
Details of the implementation can be found in the accompanying code\footnotemark[2].

\begin{table}[t]
\centering
\begin{minipage}{.5\linewidth}
\centering
\captionof*{table}{Model parameter values}
\begin{tabular}{cc}
\hline
Parameter & Value \\
\hline
\(c_i\) & 1 \\[0.5ex]
\( T_1 / \delta v_1(u) \) & \(5\frac{(u/10)^2}{1 + (u/10)^2}\) \\[0.5ex]
\( T_2 / \delta v_2(y_1) \) & \(4\frac{(y_1/0.2)^2}{1 + (y_1/0.2)^2}\) \\[0.5ex]
\hline
\end{tabular}
\end{minipage}%
\begin{minipage}{.5\linewidth}
\centering
\captionof*{table}{Threshold constants}
\begin{tabular}{cc}
\hline
Parameter & Value \\
\hline
        \(u^L\) & 0.1  \\[1ex]
        \(u^H\) & 10     \\[1ex]
        \(u^S\) & 100 \\[1ex]
        \(y_1^L\) & 0.01 \\[1ex]
        \(y_1^H\) & 0.2 \\[1ex]
        \(y_1^S\) & 1 \\[1ex]
        \(y_2^L\) & 0.2 \\[1ex]
        \(y_2^H\) & 0.3 \\[1ex]
\hline
\end{tabular}
\end{minipage}
\caption{Numerical values for parameters and constants used in generating Figure \ref{fig:seq-circuit}.}
\label{table:seq-circuit-params}
\end{table}

\subsection{Bistable genetic circuit}
\label{sec:bistable}

\begin{figure}[!t]
    \centering
    \begin{subfigure}[b]{0.48\columnwidth}
        \centering
        \includegraphics[width=\linewidth]{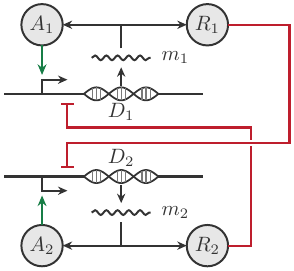}
        \caption{}
        \label{fig:toggle-genetic}
    \end{subfigure}
    \hfill
    \begin{subfigure}[b]{0.48\columnwidth}
        \centering
        \includegraphics[width=\linewidth]{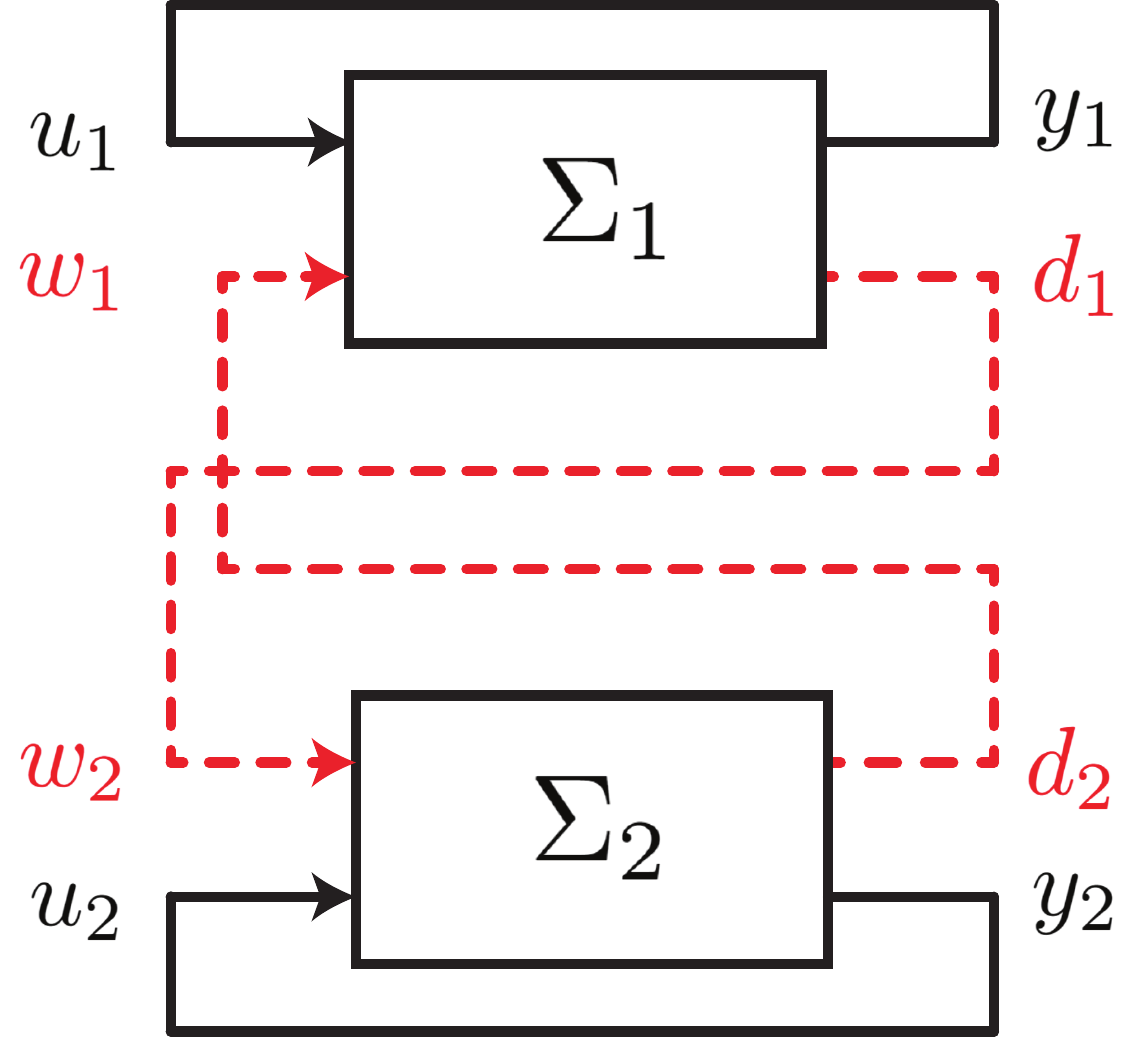}
        \caption{}
        \label{fig:toggle-blocks}
    \end{subfigure}
    \caption{\small Schematic of a genetic circuit with two genetic modules,
    each with autoregulation and mutually regulating each other. (a) Genetic
    diagram of the two modules. Green arrows denote activation and blunt-ended
    red arrows repression. (b) Block diagram of the same circuit.}
    \label{fig:toggle-schematic}
\end{figure}

\textcolor{violet}{To illustrate that the framework we have developed for computing a parameter space that satisfies specifications can be used to handle more complex specifications, we consider the design of a bistable system composed of two genetic modules mutually repressing each other~\cite{lebar}. Beyond their use for directed cell differentiation   \cite{wu2017engineering, saxena2016programmable}, these model systems     have been used to study the landscape of  attractor states of gene regulatory networks involved in natural cell differentiation~\cite{huang2007bifurcation}. Since, the intended regulatory links already implement feedback between the two modules, we ignore  resource sharing, which would implement an additional implicit feedback. The model can nevertheless be extended to account for this.    \revise{The system block diagram with explicit regulatory feedback is shown in Figure \ref{fig:toggle-schematic}, with subsystems $\Sigma_i$ defined below.}}


\textcolor{violet}{The variables \revise{$m_1$} and \revise{$m_2$} represent the mRNA produced from the transcription of subsystems \revise{$\Sigma_1$} and \revise{$\Sigma_2$}. These mRNAs encode an activator \revise{($A_1$, $A_2$)} that provides positive transcriptional feedback and a repressor \revise{($R_1$, $R_2$)} that inhibits the transcription of the other gene.
The dynamics of this circuit are given by}
\revise{
\begin{equation} \label{bistable-system}
    \begin{split}
        \dot{m}_1 &= \left(\alpha_{0,1} + \alpha_1 \frac{a_1 u_1}{k_1}\right) \frac{D_{1_\text{tot}}}{1 + \frac{a_1 u_1}{k_1} + \frac{a_1' w_1}{k_1'}} - \delta m_1 \\
        \dot A_1 &= \kappa m_1 - \gamma A_1, \quad \dot R_1 = \kappa m_1 - \gamma R_1,\\
        \dot{m}_2 &= \left(\alpha_{0,2} + \alpha_2 \frac{a_2 u_2}{k_2}\right) \frac{D_{2_\text{tot}}}{1 + \frac{a_2 u_2}{k_2} + \frac{a_2' w_2}{k_2'}} - \delta m_2 \\
        \dot A_2 &= \kappa m_2 - \gamma A_2, \quad \dot R_2 = \kappa m_2 - \gamma R_2,
   \end{split}
\end{equation}
}%
in which all  parameters are positive.
The circuit has the outputs
\revise{
$$
y_1 = (m_1, A_1), y_2 = (m_2, A_2), d_1 = R_1, d_2 = R_2
$$
}%
and interconnection rules
\revise{
\begin{equation*}
\begin{split}
u_1 = A_1 = y_{12}, \quad & w_1 = d_2, \\
u_2 = A_2 = y_{22}, \quad & w_2 = d_1,
\end{split}
\end{equation*}}%
\revise{where $y_{11} = m_1$, $y_{12} = A_1$, $y_{21} = m_2$, and $y_{22} = A_2$}.
\textcolor{violet}{Parameters \revise{$\alpha_{0,1}$} and \revise{$\alpha_{1}$} capture the leaky and transcription factor-induced transcription, respectively, of \revise{$\Sigma_1$}, while \revise{$\alpha_{0,2}$} and \revise{$\alpha_{2}$} represent the same for \revise{$\Sigma_2$}. As for the promoter of \revise{$\Sigma_1$}, the binding kinetics for activator \revise{$u_1$} are defined by \revise{$a_1$} and \revise{$k_1$}, and those for the repressor \revise{$w_1$} by \revise{$a'_1$} and \revise{$k'_1$}\revise{, with $a_2$, $k_2$, $a'_2$ and $k'_2$ playing the same roles in $\Sigma_2$}.
The gene copy number in \revise{$\Sigma_1$} is denoted by \revise{$D_{1_\text{tot}}$} and in $\Sigma_2$ by $D_{2_{\text{tot}}}$. We let $\kappa$, $\delta$ and $\gamma$ be the rate constants for mRNA translation, mRNA degradation and protein degradation respectively.}


{\color{violet} This circuit can show bistability in some parameter regimes, with an unstable steady state at intermediate activator levels and two stable ones at high levels of either
\revise{$y_{12}$ or $y_{22}$} \cite{lebar, sontag2026notebistabilitytwogenecompetitive}.
Here, we calculate  the parameter sets that put the two stable steady states in   specified regions. 
Because the repressors \revise{$R_1$ and $R_2$} and the activators \revise{$A_1$ and $A_2$} \revise{obey the same dynamics in~\eqref{bistable-system}}, we will assume that they have also identical initial conditions, so that $R_i(t)=A_i(t)$ for $i\in \{1,2\}$, and so we can remove two variables. Our analysis is therefore captured by a 4-state model involving the variables \revise{$y_{11}=m_1, y_{21}=m_2, y_{12}=A_1,$ and $y_{22}=A_2$}.}

\subsubsection{Specifications}

{\color{violet} The aim is to determine the   parameter conditions  that lead to two stable steady states in desired regions. As design parameters we have \revise{$\alpha_{0,1}, \alpha_{0,2}$} for the basal transcription rate\revise{s, $\alpha_1, \alpha_2$} for the activated rate\revise{s, and $D_{1,\text{tot}}, D_{2,\text{tot}}$} as the total gene copy number. These were selected on the grounds that promoter design and genetic cargo delivery make them straightforward to adjust in an experimental setting. All other model parameters \revise{($a_1, a_2$, $a_1', a_2'$, $k_1, k_2$, $k_1', k_2'$, $\delta$ and $\gamma$)} are held  constant.
It should be noted that bistability requires \revise{$(a_1'/k_1')(a_2'/k_2') > (a_1/k_1)(a_2/k_2)$}. Otherwise the circuit has a single steady state (see Appendix~\ref{app:bistability-necessary}).}
{\color{violet}
We    define the two state requirements
\begin{align*}
\sigma_R(y)
&:=
y_{11}\geq y_{11}^H
\land y_{21}\leq y_{21}^L
\land y_{12}\geq y_{12}^H
\land y_{22}\leq y_{22}^L,
\nonumber\\
\sigma_L(y)
&:=
y_{11}\leq y_{11}^L
\land y_{21}\geq y_{21}^H
\land y_{12}\leq y_{12}^L
\land y_{22}\geq y_{22}^H.
\label{eq:bistable-specs}
\end{align*}
\textcolor{violet}{We use $\phi$ to represent the system specification in which there is a unique stable fixed point for both $\sigma_R$ and $\sigma_L$  concurrently. As for the first state requirement, the defining thresholds are \revise{$y_{11}^H, y_{12}^H, y_{21}^L, y_{22}^L$}; here \revise{$y_{11}$} and \revise{$y_{12}$} are in the ``on'' state while \revise{$y_{21}$} and \revise{$y_{22}$} are in the ``off'' state. The second state requirement is defined in like manner by \revise{$y_{11}^L, y_{12}^L, y_{21}^{H}, y_{22}^H$}. For all parameters other than the design ones given in Table~\ref{table:toggle_switch_params} we take nominal values. 
}


\begin{table}[t]
\centering
\begin{minipage}{.5\linewidth}
\centering
\captionof*{table}{Model parameter values}
\begin{tabular}{cc}
\hline
Parameter & Value \\
\hline
\(a_1\) & 0.5 \\[0.5ex]
\(k_1\) & 1 \\[0.5ex]
\(a_1'\) & 10 \\[0.5ex]
\(k_1'\) & 1 \\[0.5ex]
\(a_2\) & 1 \\[0.5ex]
\(k_2\) & 1 \\[0.5ex]
\(a_2'\) & 10 \\[0.5ex]
\(k_2'\) & 1 \\[0.5ex]
\( \kappa \) & 20 \\[0.5ex]
\( \delta \) & 1 \\[0.5ex]
\( \gamma \) & 0.05 \\[0.5ex]
\hline
\end{tabular}
\end{minipage}%
\begin{minipage}{.5\linewidth}
\centering
\captionof*{table}{Threshold constants}
\begin{tabular}{cc}
\hline
Parameter & Value \\
\hline
\revise{\(y_{12}^H\)} & 45 \\[1ex]
\revise{\(y_{22}^L\)} & 0.02 \\[1ex]
\revise{\(y_{11}^H\)} & 1 \\[1ex]
\revise{\(y_{21}^L\)} & \(5 \times 10^{-4}\) \\[1ex]
\revise{\(y_{22}^H\)} & 90 \\[1ex]
\revise{\(y_{12}^L\)} & 0.05 \\[1ex]
\revise{\(y_{21}^{H}\)} & 0.25 \\[1ex]
\revise{\(y_{11}^L\)} & \(1 \times 10^{-3}\) \\[1ex]
\hline
\end{tabular}
\end{minipage}
\caption{Numerical values for parameters and constants used in generating Figure \ref{fig:bistable-results}.}
\label{table:toggle_switch_params}
\end{table}

}

\subsubsection{Feasible parameters for the bistable circuit}
{\color{violet}
Our goal is to obtain a feasibility condition $\psi$
for the design parameters. This is to ensure that the state requirements described by $\phi$ are met, with each of the two desired regions having a unique stable fixed point. The steady-state of the system is expressed as}
\revise{
\begin{equation*}
\begin{aligned}
\left(\alpha_{0,1}+\alpha_1\frac{a_1y_{12}}{k_1}\right)
\frac{D_{1_{\mathrm{tot}}}}
{1+\frac{a_1y_{12}}{k_1}+\frac{a_1'y_{22}}{k_1'}}
&=\delta y_{11},\\
\left(\alpha_{0,2}+\alpha_2\frac{a_2y_{22}}{k_2}\right)
\frac{D_{2_{\mathrm{tot}}}}
{1+\frac{a_2y_{22}}{k_2}+\frac{a_2'y_{12}}{k_2'}}
&=\delta y_{21}.
\end{aligned}
\end{equation*}
}
\revise{
\begin{equation}
\label{knqkvbqsfv}
\kappa y_{11}=\gamma y_{12},
\qquad
\kappa y_{21}=\gamma y_{22}.
\end{equation}
}
We introduce the lumped design parameters \revise{$p_1:=\alpha_{0,1}D_{1_{\mathrm{tot}}}$ and $p_2:=\alpha_{0,2}D_{2_{\mathrm{tot}}}$, while
$q_1:=\alpha_1D_{1_{\mathrm{tot}}}$ and $q_2:=\alpha_2D_{2_{\mathrm{tot}}}$}. We also define \revise{$b_1:=a_1/k_1$, $b_2:=a_2/k_2$,
$b_1':=a_1'/k_1'$ and $b_2':=a_2'/k_2'$}. \revise{The design parameters are collected in $p:=(p_1,p_2)$ and $q:=(q_1,q_2)$, while the $b_i$ and $b_i'$ are fixed by the promoters.}
With these in place, the steady-state conditions (in addition to ~\eqref{knqkvbqsfv}) take the form
\revise{
\begin{equation}
\label{eq:bistable-steady-state}
\begin{aligned}
\frac{p_1+b_1q_1y_{12}}
     {1+b_1y_{12}+b_1'y_{22}}
&=\delta y_{11},\\
\frac{p_2+b_2q_2y_{22}}
     {1+b_2y_{22}+b_2'y_{12}}
&=\delta y_{21}.
\end{aligned}
\end{equation}
}

{\color{violet}
We can eliminate $y_{11}$ and $y_{21}$ by applying~\eqref{knqkvbqsfv} to~\eqref{eq:bistable-steady-state} and defining $K:=\kappa/(\delta\gamma)$.
The corresponding requirements on these variables can be folded into the thresholds for $y_{12}$ and $y_{22}$. To be specific, define
$x_L:=\min\{y_{12}^L,(\kappa/\gamma)y_{11}^L\}$,
$y_L:=\max\{y_{22}^H,(\kappa/\gamma)y_{21}^H\}$,
$x_R:=\max\{y_{12}^H,(\kappa/\gamma)y_{11}^H\}$ and
$y_R:=\min\{y_{22}^L,(\kappa/\gamma)y_{21}^L\}$.
For the values given in Table~\ref{table:toggle_switch_params}, this gives $x_L=0.05$, $y_L=100$, $x_R=400$ and $y_R=0.02$. The nominal nullclines of the system along with these resulting boundaries for the state regions are depicted in Figure~\ref{fig:bistable-results}(a).

\begin{figure*}[t]
    \centering

    \begin{subfigure}[t]{0.3\textwidth}
        \centering
        \includegraphics[width=\linewidth,height=4.2cm,keepaspectratio]
        {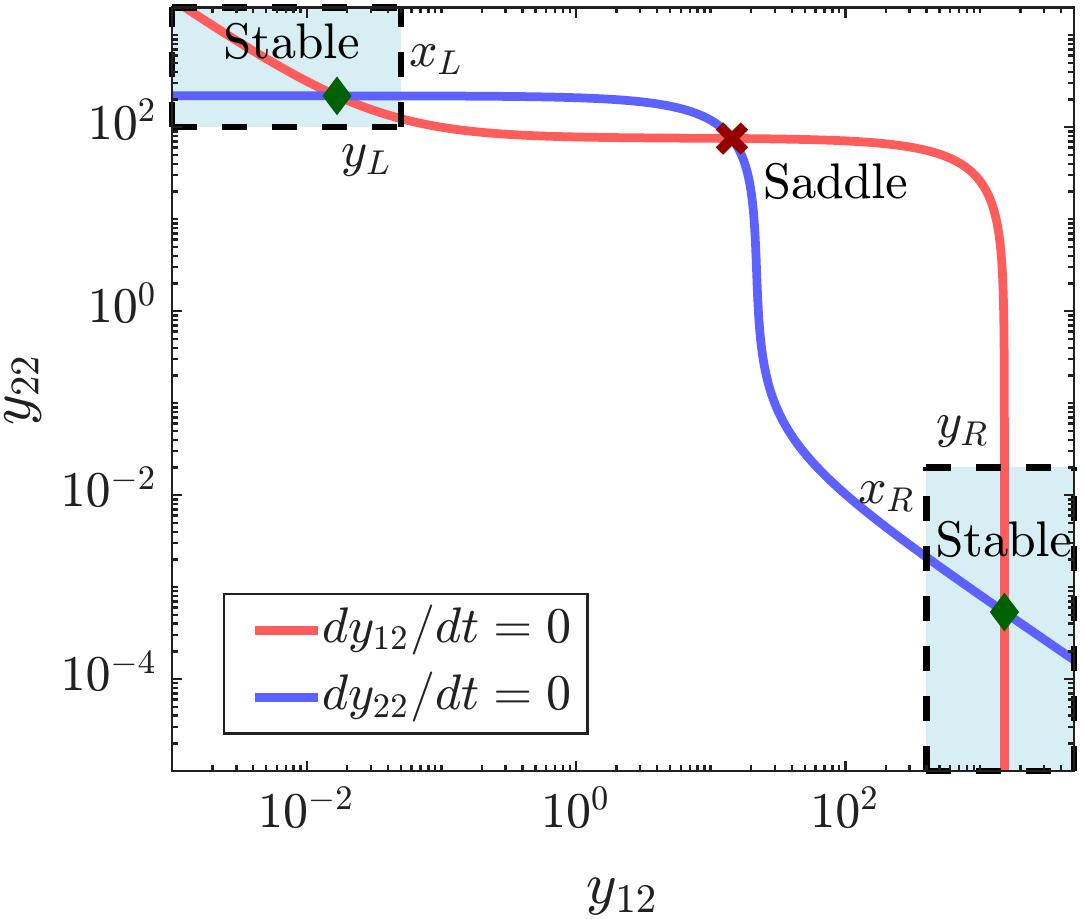}
        \caption{}
        \label{fig:nullclines}
    \end{subfigure}
    \hfill
    \begin{subfigure}[t]{0.4\textwidth}
        \centering
        \includegraphics[width=\linewidth,height=4.2cm,keepaspectratio]
        {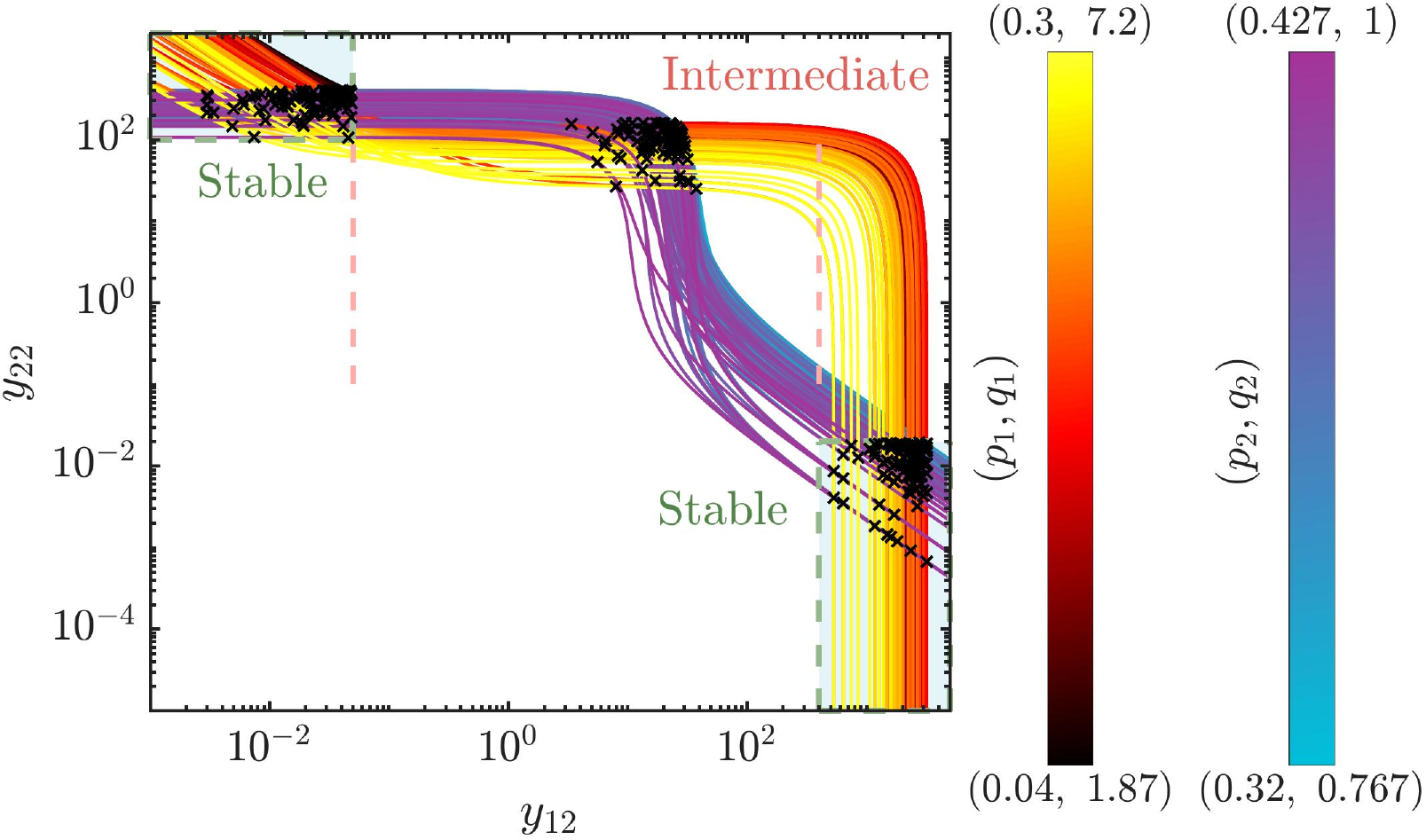}
        \caption{}
        \label{fig:feasible-nullclines}
    \end{subfigure}
    \hfill
    \begin{subfigure}[t]{0.28\textwidth}
        \centering \includegraphics[width=\linewidth,height=4.2cm,keepaspectratio]{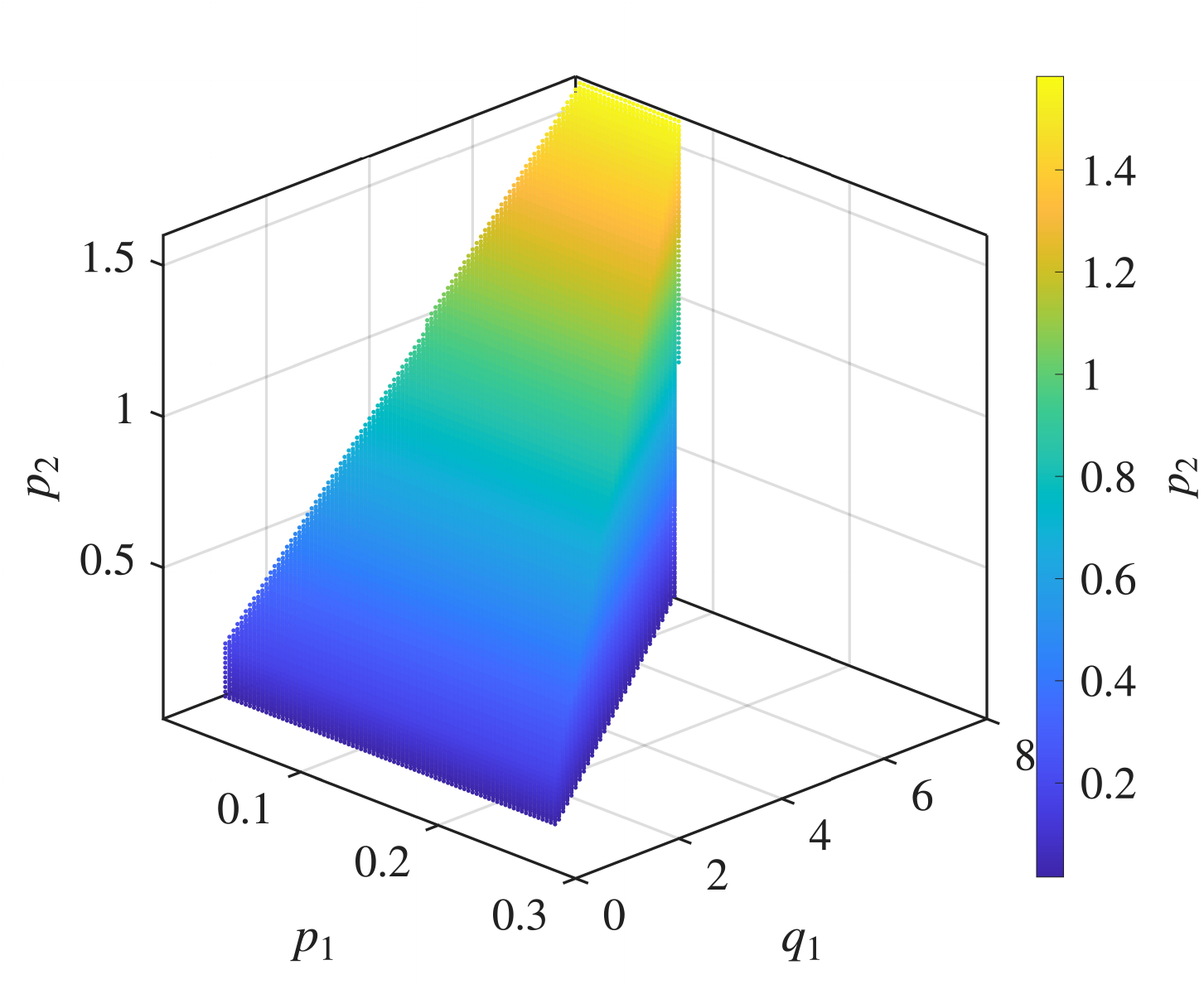}
        \caption{}
        \label{fig:feasible-contour}
    \end{subfigure}

    \caption{Bistable-circuit fixed points and feasible
    parameter region. (a) Nullclines for the nominal design
    $(p_1,q_1,p_2,q_2)=(0.06,3.80,0.02,0.55)$ together with the
    effective state-region boundaries $x_L$, $y_L$, $x_R$, and $y_R$;
    the two outer fixed points satisfy the prescribed state requirements
    and the intermediate fixed point lies between them.
    (b) Nullclines for $100$ parameter quadruples sampled from the four-dimensional feasible region; black crosses denote
    fixed points obtained independently by solving $g(x)=0$.
    (c) Feasible parameter region on the slice $q_2=0.55$, evaluated on a $101^3$ grid.}
    \label{fig:bistable-results}
\end{figure*}

We select finite bounds for the analysis, namely
$\underline x_L\in(0,x_L)$, $\overline y_L>y_L$,
$\overline x_R>x_R$ and $\underline y_R\in(0,y_R)$, in order to define the
two compact boxes
$\mathcal S_L:=[\underline x_L,x_L]\times[y_L,\overline y_L]$ and
$\mathcal S_R:=[x_R,\overline x_R]\times[\underline y_R,y_R]$.
While these auxiliary bounds are necessary to render the domains compact
for the quantifier-elimination procedure, they do not constitute any
further threshold in the system-level specification.

Our aim is to derive constraints on $(p,q)$ that will ensure a
unique fixed point for each of the two state requirements within the
boxes. The uniqueness conditions we obtain involve universally
quantified inequalities over the state variables; these are removed with
the aid of Theorem~\ref{lkhbkgk} and Remark~\ref{kdgckjqghd}. The complete derivation can be found in Appendix~\ref{app:nullcline-uniqueness}--\ref{app:intermediate-fixed-point}. Here we offer a summary of the parameter conditions that result.

To begin, set $x:=y_{12}$ and $y:=y_{22}$ throughout the
analysis and define:
\begin{equation}
\label{eq:toggle-definitions}
\begin{aligned}
h(x)&:=1+b_2'x-Kb_2q_2,\\
f_1(x)&:=\frac{Kp_1/x+Kb_1q_1-1-b_1x}{b_1'},\\
f_2(x)&:=\frac{-h(x)+\sqrt{h(x)^2+4b_2Kp_2}}{2b_2},\\
g(x)&:=f_1(x)-f_2(x).
\end{aligned}
\end{equation}
The positive zeros of $g$ (where $y=f_1(x)=f_2(x)$) are precisely the positive fixed points.

For any given box, a constraint is formed as a conjunction from three sets of conditions on the design parameters: (i) sign conditions on $g$ at the
$x$-interval endpoints to establish a zero via the intermediate value
theorem; (ii) an upper bound on $g'$ that is negative, ensuring the
zero is unique; and (iii) conditions to keep the $y$-coordinate of the
zero inside the box’s $y$-interval. We denote the constraints for
$\mathcal S_L$ and $\mathcal S_R$ by $\mathcal C_L$ and
$\mathcal C_R$; see \eqref{eq:toggle-certificate-left} and
\eqref{eq:toggle-certificate-right} of Appendix~\ref{app:upper-left}
for the explicit forms.

Condition (ii) follows from our quantifier elimination framework. For $\mathcal S_L$, we enforce $g'(x)<0$ for all $x\in[\underline x_L,x_L]$, which is a universally quantified condition and is sufficient for uniqueness.
We note that the derivative is a function of the two terms $1/x^2$ and $h(x)$, the former is monotonically decreasing in $x$ while the latter is monotonically increasing. We also note that $g'$ is monotonically decreasing in both of these arguments, which allows us to invoke Theorem~\ref{lkhbkgk} and Remark~\ref{kdgckjqghd} to eliminate $x$. Substituting the extremal values $1/x_L^2$ and $h_L:=h(\underline x_L)$ yields $g'(x)\leq\bar g_L'$ across the whole interval, where
\begin{equation}
\label{eq:toggle-gbar-left}
\begin{split}
\bar g_L':={}&
-\frac{Kp_1}{b_1'x_L^2}-\frac{b_1}{b_1'}
\\[-1mm]
&+\frac{b_2'}{2b_2}
\left(
1-\frac{h_L}
{\sqrt{h_L^2+4b_2Kp_2}}
\right),
\end{split}
\end{equation}
so it is sufficient to have $\bar g_L'<0$ for uniqueness. An analogous line of reasoning on $[x_R,\overline x_R]$ produces the bound $\bar g_R'$ in
\eqref{eq:toggle-gbar-right} (with $x_L$ and $\underline x_L$ replaced
by $\overline x_R$ and $x_R$ in~\eqref{eq:toggle-gbar-left}).

There is also an intermediate fixed point that the two constraints locate. Because $\mathcal C_L$ has $g(x_L)<0$ and $\mathcal C_R$ has $g(x_R)>0$, there is a zero of $g$ in $(x_L,x_R)$. Provided the structural condition
$b_1'b_2'>b_1b_2$ holds (as it does for the nominal values in
Table~\ref{table:toggle_switch_params}), the fixed-point equations can
have no more than three positive solutions. Hence, the system has
exactly three positive fixed points, with exactly one in each of $(\underline x_L,x_L)$, $(x_L,x_R)$ and
$(x_R,\overline x_R)$, see Proposition~\ref{prop:app-three-fixed-points}.
The outer two are locally asymptotically stable and the middle one is a
hyperbolic saddle, by the bistability result of
\cite{sontag2026notebistabilitytwogenecompetitive} and
Proposition~\ref{prop:app-three-fixed-points-stability}.

We present the final requirement on the parameters as
\begin{equation}
\label{eq:toggle-top-level-phi}
\psi(p,q):=\mathcal C_L(p,q)\wedge\mathcal C_R(p,q).
\end{equation}
This $\psi$ depends solely on the design parameters and guarantees a
unique fixed point in the two outer finite boxes and a third positive
one in between, without imposing any further state requirement on the
latter.

We note  that the square roots in~\eqref{eq:toggle-certificate-left} and~\eqref{eq:toggle-certificate-right} make them less than ideal for automated reasoning or parameter synthesis, despite their compactness and analytical convenience. To address this, we have derived an equivalent polynomial form in Appendix~\ref{app:polynomial-certificate}, by introducing auxiliary variables $\xi_L$ and $\xi_R$. Using this form, existential quantifier elimination yields the feasible parameter region:
\begin{equation}
\label{eq:toggle-polynomial-qe}
\psi(p,q)
\Longleftrightarrow
\exists\,\xi_L,\xi_R\; \mathcal P(p,q,\xi_L,\xi_R),
\end{equation}
in which $\mathcal P$ consists of only polynomial equalities and inequalities in $(p, q)$.

We implemented the equivalent polynomial representation $\mathcal P$ in the satisfiability modulo theories (SMT) solver Z3 \cite{moura2008z3} with exact rational arithmetic, which enabled millisecond-scale feasibility checks and parameter synthesis. As for validation, a comparison with direct fixed-point computation (see Appendix~\ref{app:numerical-validation}) shows that $\psi$ is sound with negligible conservatism; on a $31^4$ grid there is complete agreement for the three-fixed-point case. The feasible parameter region is visualized in Fig.~\ref{fig:bistable-results}(c) on the $q_2=0.55$ slice, and representative nullcline families from the feasible region can be seen in part (b) of the same figure.}

\section{Conclusions and future work}
\label{kljkjbgkj}
\textcolor{violet}{In this work we have addressed the problem of computing the parameter constraints for multi-module genetic circuits with feedback to ensure prescribed system-level steady-state requirements. By formulating the problem as a universal quantifier elimination, we were able to put forward a formulation that substitutes an invariance condition for the implicit fixed-point equations. Where the input/output maps are explicit, this is an exact replacement; for implicit ones, which result when there is feedback, it yields sufficient conditions provided the continuity, uniqueness and convexity assumptions hold. Our results show that when specifications are monotone with respect to the appropriate order, one can compute the least restrictive constraints for the quantifier elimination problem simply by evaluating those functions at their extrema, without requiring the specifications to be polynomial.}

\textcolor{violet}{The utility of the method was demonstrated through a multiplexed biosensor example and a two-stage signaling cascade featuring ribosome competition, and thereby implicit feedback and nonmonotone overall input/output relation. In the case of a bistable genetic network, where the feedback is explicit, we derived the parameter constraints that ensure that the two stable equilibria fall in desired boxes. An equivalent polynomial formulation was also put together for automatic synthesis by SMT solvers. Looking forward, we intend to scale the approach to handle more complex biological circuits automatically and to consider temporal specifications.}

\appendices
\section{Bistable-circuit fixed-point constraints}
\label{app:bistable-certificate-derivation}
{\color{violet}

This appendix derives the constraints $\mathcal C_L$ and
$\mathcal C_R$ of Section~\ref{sec:bistable} and gives an equivalent
polynomial form. We use the orientation $x:=y_{12}$ and $y:=y_{22}$
and let $K:=\kappa/(\delta\gamma)$. Combining
\eqref{eq:bistable-steady-state} with~\eqref{knqkvbqsfv}, the steady
states satisfy
\begin{equation}
\label{eq:app-generic-nullclines}
x=K\frac{p_1+b_1q_1x}{1+b_1x+b_1'y},
\qquad
y=K\frac{p_2+b_2q_2y}{1+b_2y+b_2'x}.
\end{equation}
We look for a unique fixed point in the upper-left box
$\mathcal S_L:=[\underline x_L,x_L]\times[y_L,\overline y_L]$ and a
unique fixed point in the lower-right box
$\mathcal S_R:=[x_R,\overline x_R]\times[\underline y_R,y_R]$.

\subsection{Nullcline reduction and uniqueness}
\label{app:nullcline-uniqueness}
Solving~\eqref{eq:app-generic-nullclines} for $y$ gives the nullclines
in~\eqref{eq:toggle-definitions}. The first one is
$f_1(x)=(Kp_1/x+Kb_1q_1-1-b_1x)/b_1'$. From the second equation, $y$
solves $b_2y^2+h(x)y-Kp_2=0$ with $h(x)=1+b_2'x-Kb_2q_2$. The two
roots have product $-Kp_2/b_2<0$, so exactly one of them is positive,
and it is $f_2(x)$ in~\eqref{eq:toggle-definitions}. The positive
fixed points are thus in one-to-one correspondence with the zeros of
$g(x):=f_1(x)-f_2(x)$ with $x>0$.

Differentiating gives $g'(x)=F\bigl(1/x^2,h(x)\bigr)$, where
\begin{equation}
\label{eq:app-gprime}
\begin{split}
F(z_1,z_2):={}&
-\frac{Kp_1}{b_1'}z_1-\frac{b_1}{b_1'}\\
&+\frac{b_2'}{2b_2}
\left(
1-\frac{z_2}{\sqrt{z_2^2+4b_2Kp_2}}
\right).
\end{split}
\end{equation}
Both partial derivatives of $F$ are negative, since
$\partial F/\partial z_1=-Kp_1/b_1'$ and
$\partial F/\partial z_2=-2b_2'Kp_2/(z_2^2+4b_2Kp_2)^{3/2}$.

\begin{lemma}
\label{lem:app-unique-left}
Let $0<a<b$. If $g(a)>0$, $g(b)<0$, and
$F(1/b^2,h(a))<0$, then $g'(x)<0$ for all $x\in[a,b]$, and $g$ has
exactly one zero $x^*\in(a,b)$.
\end{lemma}

\begin{proof}
On $[a,b]$, $1/x^2$ decreases and $h(x)$ increases. The curve
$x\mapsto(1/x^2,h(x))$ therefore stays in the rectangle
$[1/b^2,1/a^2]\times[h(a),h(b)]$. We relax the curve to this rectangle
and apply Theorem~\ref{lkhbkgk} and Remark~\ref{kdgckjqghd} to its two
coordinates. Since $F$ decreases in both arguments, its maximum over
the rectangle is $F(1/b^2,h(a))$, and so
$g'(x)\leq F(1/b^2,h(a))<0$ on $[a,b]$. By continuity and the signs at
the endpoints, $g$ has a zero in $(a,b)$. It is unique because $g$ is
strictly decreasing.
\end{proof}

This relaxation is in general conservative. The extrema of $1/x^2$ and
$h(x)$ used in $F(1/b^2,h(a))$ are attained at opposite endpoints, so
the pair $(1/b^2,h(a))$ need not correspond to any single value of $x$.

For the two boxes, the bound of Lemma~\ref{lem:app-unique-left} reads
as follows. With $[a,b]=[\underline x_L,x_L]$ it is
$F(1/x_L^2,h(\underline x_L))=\bar g_L'$
in~\eqref{eq:toggle-gbar-left}. With $[a,b]=[x_R,\overline x_R]$ it is
\begin{equation}
\label{eq:toggle-gbar-right}
\begin{split}
\bar g_R':={}&F(1/\overline x_R^2,h(x_R))
=-\frac{Kp_1}{b_1'\overline x_R^2}-\frac{b_1}{b_1'}
\\[-1mm]
&+\frac{b_2'}{2b_2}
\left(
1-\frac{h(x_R)}
{\sqrt{h(x_R)^2+4b_2Kp_2}}
\right).
\end{split}
\end{equation}

\subsection{State requirements and constraints}
\label{app:upper-left}
We still have to place the zero of $g$ within the $y$-interval of each
box. Since $f_1'(x)=-Kp_1/(b_1'x^2)-b_1/b_1'<0$, $f_1$ is strictly
decreasing on $(0,\infty)$ and hence invertible. For $c>0$, the unique
positive solution of $f_1(x)=c$ is $\chi(c)=f_1^{-1}(c)$, with
\begin{equation}
\begin{aligned}
\chi(y)
:=\frac{1}{2b_1}\Bigl(
&-(1+b_1'y-Kb_1q_1)\\
&+\sqrt{(1+b_1'y-Kb_1q_1)^2+4b_1Kp_1}
\Bigr).
\end{aligned}
\label{eq:chi-def}
\end{equation}

\begin{lemma}
\label{lem:app-vertical-left}
Under the hypotheses of Lemma~\ref{lem:app-unique-left}, let
$x^*\in(a,b)$ be the unique zero of $g$ and $y^*:=f_1(x^*)$. For
$c>0$, let $\chi_c:=\chi(c)$. Then
\[
\begin{aligned}
y^*\geq c
&\iff
\chi_c>a
\ \wedge\
\bigl(\chi_c\geq b\ \vee\ f_2(\chi_c)\geq c\bigr),\\
y^*\leq c
&\iff
\chi_c<b
\ \wedge\
\bigl(\chi_c\leq a\ \vee\ f_2(\chi_c)\leq c\bigr).
\end{aligned}
\]
\end{lemma}

\begin{proof}
Since $f_1$ is strictly decreasing and $f_1(\chi_c)=c$, $y^*\geq c$
holds if and only if $x^*\leq\chi_c$. If $\chi_c\leq a$, this cannot
hold because $x^*>a$. If $\chi_c\geq b$, it holds because $x^*<b$.
Otherwise $a<\chi_c<b$, and since $g$ is strictly decreasing on $[a,b]$
with $g(x^*)=0$, we have $x^*\leq\chi_c$ if and only if
$g(\chi_c)\leq0$, that is, $f_2(\chi_c)\geq c$. The second equivalence
follows in the same way from $y^*\leq c\iff x^*\geq\chi_c$. This
fails for $\chi_c\geq b$, holds for $\chi_c\leq a$, and is otherwise
equivalent to $g(\chi_c)\geq0$, that is, $f_2(\chi_c)\leq c$.
\end{proof}

For the upper-left box, we apply
Lemmas~\ref{lem:app-unique-left}--\ref{lem:app-vertical-left} with
$[a,b]=[\underline x_L,x_L]$, the lower bound $c=y_L$ and the upper
bound $c=\overline y_L$. With $\chi_L:=\chi(y_L)$ and
$\overline\chi_L:=\chi(\overline y_L)$ we obtain the constraint
\begin{equation}
\label{eq:toggle-certificate-left}
\begin{split}
\mathcal C_L:={}&
[g(\underline x_L)>0]\wedge[g(x_L)<0]\wedge[\bar g_L'<0]
\\[-1mm]
&{}\wedge[\chi_L>\underline x_L]
\wedge[\chi_L\geq x_L\vee f_2(\chi_L)\geq y_L]
\\[-1mm]
&{}\wedge[\overline\chi_L<x_L]
\wedge[\overline\chi_L\leq\underline x_L
\vee f_2(\overline\chi_L)\leq\overline y_L].
\end{split}
\end{equation}
For the lower-right box, we take $[a,b]=[x_R,\overline x_R]$, the
upper bound $c=y_R$ and the lower bound $c=\underline y_R$. With
$\chi_R:=\chi(y_R)$ and $\underline\chi_R:=\chi(\underline y_R)$ we
obtain
\begin{equation}
\label{eq:toggle-certificate-right}
\begin{split}
\mathcal C_R:={}&
[g(x_R)>0]\wedge[g(\overline x_R)<0]\wedge[\bar g_R'<0]
\\[-1mm]
&{}\wedge[\chi_R<\overline x_R]
\wedge[\chi_R\leq x_R\vee f_2(\chi_R)\leq y_R]
\\[-1mm]
&{}\wedge[\underline\chi_R>x_R]
\wedge[\underline\chi_R\geq\overline x_R
\vee f_2(\underline\chi_R)\geq\underline y_R].
\end{split}
\end{equation}

\begin{proposition}
\label{prop:app-certificate-left}
If $\mathcal C_L$ in~\eqref{eq:toggle-certificate-left} holds, then
\eqref{eq:app-generic-nullclines} has exactly one fixed point in
$(\underline x_L,x_L)\times[y_L,\overline y_L]$. If $\mathcal C_R$
in~\eqref{eq:toggle-certificate-right} holds, then
\eqref{eq:app-generic-nullclines} has exactly one fixed point in
$(x_R,\overline x_R)\times[\underline y_R,y_R]$.
\end{proposition}

\begin{proof}
In each constraint, the first line gives exactly one intersection
with $x$ in the interval by Lemma~\ref{lem:app-unique-left}, and the
last two lines place it in the $y$-interval by
Lemma~\ref{lem:app-vertical-left}.
\end{proof}

\subsection{Intermediate fixed point}
\label{app:intermediate-fixed-point}
Since both outer regions use the same function $g$, a third
intersection lies between them.

\begin{lemma}
\label{lem:app-middle}
If $\mathcal C_L$ and $\mathcal C_R$ hold, then $g$ has at least
one zero $x_M\in(x_L,x_R)$.
\end{lemma}

\begin{proof}
$\mathcal C_L$ contains $g(x_L)<0$ and $\mathcal C_R$ contains
$g(x_R)>0$. Since $0<x_L<x_R$ and $g$ is continuous on $[x_L,x_R]$,
the intermediate value theorem gives a zero $x_M\in(x_L,x_R)$.
\end{proof}

To show that there is no other positive fixed point, let
$A(x):=Kp_1+x(Kb_1q_1-1-b_1x)$ and $H(x):=1+b_2'x-Kb_2q_2$. At a
positive fixed point $y=A(x)/(b_1'x)$, and substituting into the
second equation of~\eqref{eq:app-generic-nullclines} gives
\begin{equation}
\label{eq:app-reduced-polynomial}
P(x):=
b_2A(x)^2+b_1'xH(x)A(x)-Kp_2(b_1'x)^2=0.
\end{equation}
This quartic has constant coefficient $b_2K^2p_1^2>0$ and leading
coefficient $b_1(b_1b_2-b_1'b_2')$.

\begin{lemma}
\label{lem:app-at-most-three}
If $b_1'b_2'>b_1b_2$, the fixed-point equations have at most three
positive solutions.
\end{lemma}

\begin{proof}
If $b_1'b_2'>b_1b_2$, the leading coefficient $c$ of $P$ is negative
and $P(0)$ is positive. Writing $P(x)=c\prod_{i=1}^4(x-r_i)$ over the
roots of $P$ and evaluating at $x=0$ gives $P(0)=c(-1)^4\prod_i r_i$,
so the product of the roots is $P(0)/c$, which is negative. This is
the degree-four case of Vieta's
formulas~\cite[Eq.~(1.11.10)]{dlmf}. Four positive roots, counted
with multiplicity, would have a positive product, so $P$ has at most
three positive roots.
Every positive fixed point gives a positive root of $P$
through~\eqref{eq:app-reduced-polynomial}, and the claim follows.
\end{proof}

\begin{remark}
\label{rem:app-at-most-three-unconditional}
The hypothesis $b_1'b_2'>b_1b_2$ enters the proof above only through
the sign of the product of the roots of $P$. Proposition~1
of~\cite{sontag2026notebistabilitytwogenecompetitive} obtains the
same bound of at most three positive fixed points for all positive
$b_i$ and $b_i'$, by counting the sign changes of $g$ at the
endpoints of its domain. We keep the form above because its proof
uses only the polynomial $P$ introduced here.
\end{remark}

\begin{proposition}
\label{prop:app-three-fixed-points}
Suppose $\mathcal C_L$ and $\mathcal C_R$ hold. Then
$b_1'b_2'>b_1b_2$ and the system has exactly three positive fixed
points, one with $x\in(\underline x_L,x_L)$, one with
$x\in(x_L,x_R)$ and one with $x\in(x_R,\overline x_R)$.
\end{proposition}

\begin{proof}
Proposition~\ref{prop:app-certificate-left} gives one positive fixed
point in each outer box and Lemma~\ref{lem:app-middle} a third one
between them. They are distinct, since their $x$-coordinates lie in
disjoint intervals, so the system has at least three positive fixed
points. Proposition~\ref{prop:app-bistability-necessary} below then
gives $b_1'b_2'>b_1b_2$, and Lemma~\ref{lem:app-at-most-three} rules
out any other.
\end{proof}

\begin{remark}
\label{rem:app-constraint-chain}
The results above compose in one direction. The constraints
$\mathcal C_L$ and $\mathcal C_R$ force at least three positive fixed
points, at least three positive fixed points force
$b_1'b_2'>b_1b_2$, and that inequality forces at most three. The
inequality is therefore implied by the constraints and need not be
assumed separately. Proposition~\ref{prop:app-bistability-necessary}
is proved from the nullcline reduction of
Section~\ref{app:nullcline-uniqueness} alone, so the chain is not
circular.
\end{remark}

\begin{proposition}[Stability of the three fixed points]
\label{prop:app-three-fixed-points-stability}
Suppose the conditions of
Proposition~\ref{prop:app-three-fixed-points} hold. Then the two
outer fixed points are locally asymptotically stable equilibria of
the four-state model obtained from~\eqref{bistable-system}, while
the intermediate fixed point is a hyperbolic saddle.
\end{proposition}

\begin{proof}
Let $m:=[y_{11}\ y_{21}]^\top$ and $A:=[y_{12}\ y_{22}]^\top$. After
setting $d_1=y_{12}$ and $d_2=y_{22}$ as in the main text, the
four-state model obtained from~\eqref{bistable-system} reads
\begin{equation}
\label{eq:app-four-state-model}
\dot m=P(A)-\delta m,
\qquad
\dot A=\kappa m-\gamma A,
\end{equation}
where $P(A)$ has the entries
$(p_1+b_1q_1A_1)/(1+b_1A_1+b_1'A_2)$ and
$(p_2+b_2q_2A_2)/(1+b_2A_2+b_2'A_1)$. At a fixed point
$m^*=(\gamma/\kappa)A^*$, so the fixed points are those of the
two-dimensional system
\begin{equation}
\label{eq:app-two-state-model}
\dot A=P(A)-\frac{\delta\gamma}{\kappa}A.
\end{equation}
With $x_1=A_1=y_{12}=x$ and $x_2=A_2=y_{22}=y$, the fixed points
of~\eqref{eq:app-two-state-model} are exactly the positive zeros of
$g$ in~\eqref{eq:toggle-definitions}. System~\eqref{eq:app-two-state-model}
also has the two-gene competitive form
of~\cite{sontag2026notebistabilitytwogenecompetitive}, with
$\alpha_{01}=p_1$, $\alpha_{02}=p_2$, $\alpha_1=q_1$, $\alpha_2=q_2$,
$K_1=1/b_1$, $K_2=1/b_2$, $K_{21}=1/b_1'$, $K_{12}=1/b_2'$ and
$\delta_1=\delta_2=\delta\gamma/\kappa$. Under this identification our
nullclines $f_1$ and $f_2$ in~\eqref{eq:toggle-definitions} are the
branches written as $h$ and $\ell$
in~\cite{sontag2026notebistabilitytwogenecompetitive}, our
$g=f_1-f_2$ is the function denoted there by $H$, and the quartic $P$
of~\eqref{eq:app-reduced-polynomial} is the degree-four polynomial of
Lemma~2 of that reference. By Proposition~\ref{prop:app-three-fixed-points} it has exactly three
distinct positive equilibria. It is shown in Theorem~1
of~\cite{sontag2026notebistabilitytwogenecompetitive} that a two-gene
competitive system of this form with exactly three distinct positive
equilibria has all of them nondegenerate, with the two outer ones
hyperbolic asymptotically stable nodes and the intermediate one a
hyperbolic saddle. No transversality or nondegeneracy hypothesis is needed, as noted in Remark~3 of~\cite{sontag2026notebistabilitytwogenecompetitive}.

Let us now carry this classification over
to~\eqref{eq:app-four-state-model}. Let
$B:=DP(A^*)=\partial P/\partial A|_{A=A^*}$. At corresponding
equilibria, the Jacobian of~\eqref{eq:app-two-state-model} is
$J_2=B-(\delta\gamma/\kappa)I_2$, and that
of~\eqref{eq:app-four-state-model} is
\begin{equation}
\label{eq:app-four-state-jacobian}
J_4
=
\begin{bmatrix}
-\delta I_2 & B\\
\kappa I_2 & -\gamma I_2
\end{bmatrix}.
\end{equation}
If $\nu$ is an eigenvalue of $J_2$, the two corresponding eigenvalues
$\lambda$ of $J_4$ are the roots of
\begin{equation}
\label{eq:app-eigenvalue-relation}
\lambda^2+(\delta+\gamma)\lambda-\kappa\nu=0.
\end{equation}
In fact, the two lower blocks of $\lambda I_4-J_4$ are multiples of
$I_2$ and commute, so
$\det(\lambda I_4-J_4)=\det\bigl((\lambda+\delta)(\lambda+\gamma)I_2-\kappa B\bigr)$.
Since $B=J_2+(\delta\gamma/\kappa)I_2$, each eigenvalue $\nu$ of $J_2$
contributes the factor
$(\lambda+\delta)(\lambda+\gamma)-\kappa\nu-\delta\gamma
=\lambda^2+(\delta+\gamma)\lambda-\kappa\nu$.

At an outer equilibrium,
\cite{sontag2026notebistabilitytwogenecompetitive} gives two real
negative eigenvalues $\nu$ of $J_2$. Then $\delta+\gamma>0$ and
$-\kappa\nu>0$, so both roots of~\eqref{eq:app-eigenvalue-relation}
have negative real parts. All four eigenvalues of $J_4$ thus have
negative real parts, and the equilibrium
of~\eqref{eq:app-four-state-model} is locally asymptotically stable.
At the intermediate equilibrium, $J_2$ has one negative and one
positive real eigenvalue. The negative one again gives two roots with
negative real parts. For the positive one, the constant term
$-\kappa\nu$ of~\eqref{eq:app-eigenvalue-relation} is negative, so the
quadratic has one positive and one negative real root. The
Jacobian~\eqref{eq:app-four-state-jacobian} therefore has exactly one
unstable eigenvalue, and the intermediate equilibrium
of~\eqref{eq:app-four-state-model} is a hyperbolic saddle.
\end{proof}

\begin{remark}
\label{rem:app-global-convergence}
Theorem~1 of~\cite{sontag2026notebistabilitytwogenecompetitive} says
more than we use here. Under the same hypothesis of exactly three
distinct positive equilibria, every solution
of~\eqref{eq:app-two-state-model} that starts in the open positive
quadrant remains there, is defined for all $t\ge0$, and converges to
one of the three equilibria. The quadrant is the disjoint union of
the basins of the two stable nodes and the one-dimensional stable
manifold of the saddle. A design that meets $\mathcal C_L$ and
$\mathcal C_R$ therefore admits no sustained oscillations, and almost
every initial condition settles into one of the two prescribed boxes.
\end{remark}

\subsection{Equivalent polynomial representation}
\label{app:polynomial-certificate}

For automated reasoning, the radicals in $\mathcal C_L$ and
$\mathcal C_R$ can be removed exactly with auxiliary variables. We keep
$A(x)$ and $H(x)$ as above, so that $f_1(x)=A(x)/(b_1'x)$. For the
upper-left constraint, let $\xi_L:=(y_\ell,y_r,s_L,x_L^*,y_L^*)$ and
consider
\begin{equation}
\label{eq:app-poly-cert-left}
\begin{aligned}
&y_\ell>0,\quad
b_2y_\ell^2+H(\underline x_L)y_\ell-Kp_2=0,\\
&\hspace{12mm}
A(\underline x_L)-b_1'\underline x_Ly_\ell>0,\\
&y_r>0,\quad
b_2y_r^2+H(x_L)y_r-Kp_2=0,\\
&\hspace{12mm}
A(x_L)-b_1'x_Ly_r<0,\\
&s_L>0,\quad
s_L^2-H(\underline x_L)^2-4b_2Kp_2=0,\\
&s_L\!\left(
b_1'b_2'x_L^2-2b_2Kp_1-2b_2b_1x_L^2
\right)\\[-1mm]
&\hspace{12mm}
-b_1'b_2'x_L^2H(\underline x_L)<0,\\
&\underline x_L<x_L^*<x_L,\qquad
y_L\leq y_L^*\leq\overline y_L,\\
&x_L^*(1+b_1x_L^*+b_1'y_L^*)
-K(p_1+b_1q_1x_L^*)=0,\\
&y_L^*(1+b_2y_L^*+b_2'x_L^*)
-K(p_2+b_2q_2y_L^*)=0.
\end{aligned}
\end{equation}
For the lower-right constraint, let
$\xi_R:=(y_\ell^R,y_r^R,s_R,x_R^*,y_R^*)$ and consider the system
obtained from~\eqref{eq:app-poly-cert-left} by the substitutions
\begin{equation}
\label{eq:app-poly-cert-right}
\begin{aligned}
(\underline x_L,\,x_L,\,y_L,\,\overline y_L)
&\mapsto
(x_R,\,\overline x_R,\,\underline y_R,\,y_R),\\
(y_\ell,\,y_r,\,s_L,\,x_L^*,\,y_L^*)
&\mapsto
(y_\ell^R,\,y_r^R,\,s_R,\,x_R^*,\,y_R^*).
\end{aligned}
\end{equation}
All polynomials in~\eqref{eq:app-poly-cert-left}
and~\eqref{eq:app-poly-cert-right} have total degree at most two in
the design parameters and the auxiliary variables $(p,q,\xi_L,\xi_R)$.

\begin{proposition}
\label{prop:app-poly-equivalence}
Let $\mathcal P_L(p,q,\xi_L)$ and $\mathcal P_R(p,q,\xi_R)$ denote
\eqref{eq:app-poly-cert-left} and~\eqref{eq:app-poly-cert-right}, and
let $\mathcal P(p,q,\xi_L,\xi_R):=\mathcal P_L(p,q,\xi_L)\wedge
\mathcal P_R(p,q,\xi_R)$. Then
$\mathcal C_L(p,q)\iff\exists\,\xi_L\;\mathcal P_L(p,q,\xi_L)$ and
$\mathcal C_R(p,q)\iff\exists\,\xi_R\;\mathcal P_R(p,q,\xi_R)$.
Consequently,
$\psi(p,q)\iff\exists\,\xi_L,\xi_R\;\mathcal P(p,q,\xi_L,\xi_R)$,
which is~\eqref{eq:toggle-polynomial-qe}.
\end{proposition}

\begin{proof}
Consider the left constraint. The positive roots $y_\ell$ and $y_r$
of the quadratic of the second nullcline are uniquely
$f_2(\underline x_L)$ and $f_2(x_L)$. The first two pairs of
constraints in~\eqref{eq:app-poly-cert-left} are thus equivalent to
$g(\underline x_L)>0$ and $g(x_L)<0$. In the same way, $s_L>0$ and
$s_L^2=H(\underline x_L)^2+4b_2Kp_2$ give
$s_L=\sqrt{H(\underline x_L)^2+4b_2Kp_2}$ uniquely, and multiplying
$\bar g_L'<0$ by the positive quantity $2b_2b_1'x_L^2s_L$ gives exactly
the corresponding polynomial inequality. These constraints are
therefore equivalent to the endpoint and monotonicity conditions in
$\mathcal C_L$, and by Lemma~\ref{lem:app-unique-left} they determine a
unique intersection in $(\underline x_L,x_L)$. The remaining
constraints require $(x_L^*,y_L^*)$ to be an intersection in that
interval with $y_L\leq y_L^*\leq\overline y_L$. By uniqueness, this
witness is the intersection found above, so these constraints are
equivalent to the vertical conditions of
Lemma~\ref{lem:app-vertical-left}. Conversely, if $\mathcal C_L$
holds, then $y_\ell=f_2(\underline x_L)$, $y_r=f_2(x_L)$,
$s_L=\sqrt{H(\underline x_L)^2+4b_2Kp_2}$ and $(x_L^*,y_L^*)$ equal to
the left intersection
satisfy~\eqref{eq:app-poly-cert-left}.

The right constraint is handled in the same way after the
substitutions~\eqref{eq:app-poly-cert-right}. The endpoint conditions
become $g(x_R)>0$ and $g(\overline x_R)<0$, the monotonicity
inequality comes from multiplying $\bar g_R'<0$ by the positive
quantity $2b_2b_1'\overline x_R^2s_R$, and
Lemmas~\ref{lem:app-unique-left}--\ref{lem:app-vertical-left} are
applied with $[a,b]=[x_R,\overline x_R]$.
\end{proof}

\subsection{Numerical validation and SMT implementation}
\label{app:numerical-validation}

For the numerical study, we fix
$\mathcal S_L=[10^{-3},0.05]\times[100,2000]$ and
$\mathcal S_R=[400,5000]\times[10^{-5},0.02]$, and we sample
$p_1\in[10^{-5},0.30]$, $q_1\in[0,8]$, $p_2\in[10^{-5},1.60]$ and
$q_2\in[0,1]$ on a uniform grid of $31^4=923{,}521$ points. To check
the constraints independently, we solve $g(x)=f_1(x)-f_2(x)=0$ directly
at every grid point and sort the positive fixed points into
$\mathcal S_L$, $(x_L,x_R)$ and $\mathcal S_R$.

The constraints accept $165{,}526$ parameter vectors. Each of them has
exactly three positive fixed points, one in $\mathcal S_L$, one with
$x\in(x_L,x_R)$ and one in $\mathcal S_R$, as
Proposition~\ref{prop:app-three-fixed-points} predicts. Direct root computation finds
exactly the same $165{,}526$ vectors with this pattern, which gives
$100\%$ agreement on the whole grid. It finds only two more vectors
with a fixed point in each outer box. Neither has an intermediate fixed
point, so they do not show the three-fixed-point
configuration.

The $101^3$ grid of Fig.~\ref{fig:bistable-results}(c) contains
$220{,}785$ feasible parameter triples, and all $100$ sampled
quadruples in Fig.~\ref{fig:bistable-results}(b) show the left, intermediate and right fixed points.





Finally, we implemented the equivalent polynomial representation in
Z3 with exact rational arithmetic. For the nominal design
$(p_1,q_1,p_2,q_2)=(0.06,3.8,0.02,0.55)$, Z3 verified feasibility in
$3.50\,\mathrm{ms}$ and returned the fixed-point witnesses
$(x_L^*,y_L^*)=(0.01679,218.87)$ and
$(x_R^*,y_R^*)=(1518.02,5.347\times10^{-4})$. With all four design
parameters free over the prescribed domain, Z3 synthesized the
feasible design $(p_1,q_1,p_2,q_2)=(0.17333,1.61011,0.007475,0.75)$ in
$2.25\,\mathrm{ms}$ (mean $2.18\,\mathrm{ms}$ over 20 repetitions, all
returning \texttt{sat}). With $q_2$ fixed in turn to eight values
between $0.30$ and $1.00$, every synthesis query for $(p_1,q_1,p_2)$
was feasible and solved in at most $2.55\,\mathrm{ms}$.

\subsection{A necessary condition for bistability}
\label{app:bistability-necessary}
At an equilibrium of~\eqref{eq:app-four-state-model} we have
$m^*=(\gamma/\kappa)A^*$, so the equilibria correspond one to one with
the solutions of~\eqref{eq:app-generic-nullclines}. If an entry of $m$
vanishes, the same entry of $\dot m$ equals an entry of $P(A)$, which
is positive because $p_1,p_2>0$. No equilibrium in the nonnegative
orthant can then have a zero coordinate, and we only need to count the
positive solutions of~\eqref{eq:app-generic-nullclines}.

\begin{proposition}
\label{prop:app-bistability-necessary}
If $b_1'b_2'\leq b_1b_2$, then~\eqref{eq:app-generic-nullclines} has
exactly one positive solution, and the four-state
model~\eqref{eq:app-four-state-model} has exactly one equilibrium in the
nonnegative orthant. In particular, the circuit is not bistable.
\end{proposition}

\begin{proof}
By Appendix~\ref{app:nullcline-uniqueness}, the positive solutions
of~\eqref{eq:app-generic-nullclines} are the points $(x,f_1(x))$ with
$x>0$, $g(x)=0$ and $f_1(x)>0$. The function $f_1$ is strictly
decreasing, tends to $+\infty$ as $x\to0^+$, and vanishes only at
$\hat x>0$, the positive root of $A(x)$. Since $f_2>0$, every positive
solution has $x\in(0,\hat x)$. On this interval $g$ is continuously
differentiable, with $g(x)\to+\infty$ as $x\to0^+$ and
$g(\hat x)=-f_2(\hat x)<0$, so $g$ has at least one zero there.

Let $x^*$ be such a zero and $y^*:=f_1(x^*)=f_2(x^*)$. We have
$f_1'(x^*)=-(Kp_1/x^{*2}+b_1)/b_1'$. Differentiating
$b_2f_2^2+hf_2-Kp_2=0$ gives $f_2'=-b_2'f_2/(2b_2f_2+h)$, and since
$h(x^*)=Kp_2/y^*-b_2y^*$, we obtain
$f_2'(x^*)=-b_2'y^{*2}/(Kp_2+b_2y^{*2})$. Hence $g'(x^*)<0$ if and
only if $(Kp_1/x^{*2}+b_1)(Kp_2+b_2y^{*2})>b_1'b_2'y^{*2}$. The
left-hand side equals
$K^2p_1p_2/x^{*2}+Kp_1b_2y^{*2}/x^{*2}+Kb_1p_2+b_1b_2y^{*2}$. Its first
three terms are positive and $b_1b_2\geq b_1'b_2'$, so the inequality
holds and $g'<0$ at every zero of $g$.

The zeros of $g$ are therefore isolated, and they lie in a compact
subinterval of $(0,\hat x)$, since $g$ is positive near $0$ and
negative near $\hat x$. If $x_a<x_b$ were consecutive zeros, $g$ would
be negative just after $x_a$ and positive just before $x_b$, and the
intermediate value theorem would give a zero between them. Hence $g$
has exactly one zero, \eqref{eq:app-generic-nullclines} has exactly
one positive solution, and the four-state model has exactly one
equilibrium. It cannot have two stable ones.
\end{proof}

In terms of the binding constants, bistability thus requires
$(a_1'/k_1')(a_2'/k_2')>(a_1/k_1)(a_2/k_2)$. This is the structural
condition of Lemma~\ref{lem:app-at-most-three}. When it holds there
are at most three positive equilibria, and when it fails there is
exactly one. In particular, $b_1=b_1'$ and $b_2=b_2'$ together exclude
bistability, but a single equality does not. For instance, let us keep
the nominal values of Table~\ref{table:toggle_switch_params} and the
nominal design $(p_1,q_1,p_2,q_2)=(0.06,3.8,0.02,0.55)$ but set
$a_2'=1$, so that $b_2'=b_2=1$. Then $b_1'b_2'=10>0.5=b_1b_2$, and the
four-state model has two locally asymptotically stable equilibria, at
$(x,y)\approx(0.0168,219.0)$ and $(1517.9,0.0062)$, and a saddle at
$(150.7,68.4)$. For the nominal values themselves, $b_1=0.5$,
$b_1'=10$, $b_2=1$ and $b_2'=10$. Hence $b_1'b_2'=100>0.5=b_1b_2$, so
the hypothesis of Proposition~\ref{prop:app-bistability-necessary}
fails and the necessary condition for bistability is met.

}

\section*{Acknowledgements}

We are grateful to Richard M. Murray for helpful conversations over the course of this project.
{I. Incer was with the California Institute of Technology during the completion of this work.
}

\color{black}
\bibliographystyle{IEEEtran}
\bibliography{references}




\end{document}